\documentclass[a4paper,11pt]{article}
\usepackage{jheppub} 
\usepackage{lineno}
\usepackage{braket}
\usepackage{hyperref}
\usepackage{cleveref}
\usepackage{tikz}
\usepackage{graphicx}
\usetikzlibrary{arrows.meta,calc}
\usepackage{pgfplots}
\pgfplotsset{compat=1.18}

\newcommand{\Tr}{\operatorname{Tr}}

\newcommand{\Var}{\operatorname{Var}}
\newcommand{\Cov}{\operatorname{Cov}}

\newcommand{\cO}{\mathcal O}
\newcommand{\cQ}{\mathcal Q}

\newcommand{\cP}{\mathcal P}
\newcommand{\dd}{\mathrm d}
\newcommand{\ee}{\mathrm e}
\newcommand{\ii}{\mathrm i}
\newcommand{\one}{\mathbf 1}
\newcommand{\order}{\mathcal O}

\newcommand{\ketbra}[2]{\ket{#1}\!\bra{#2}}
\newcommand{\absq}[1]{\left|#1\right|^{2}}

\newcommand{\Denom}{B}
\newcommand{\YLabel}{E_m-\dfrac{\log\lvert \mathcal{O}_{nm}\rvert^2}{\Denom}}
\definecolor{ink}{RGB}{20,37,73}
\definecolor{supportred}{RGB}{220,20,30}
\tikzset{
  every picture/.style={
    line cap=round,line join=round,font=\small
  },
  axis/.style={draw=ink,line width=1pt, -{Latex[length=2.5mm,width=1.7mm]}},
  outline/.style={draw=ink,line width=1pt},
  support/.style={draw=supportred,line width=1.1pt},
  family/.style={draw=supportred,line width=.9pt, dash pattern=on 4.2pt off 3.2pt},
  hidden/.style={draw=ink,line width=.85pt, dash pattern=on 3.3pt off 2.7pt},
  callout/.style={draw=ink,line width=.8pt, -{Latex[length=2mm,width=1.35mm]}},
  annotation/.style={align=left,inner sep=1.5pt,text=ink}
}
\newcommand{\Axes}{%
  \draw[axis] (-.55,0)--(5.55,0);
  \draw[axis] (0,-.80)--(0,5.05);
  \node[anchor=north west,text=ink] at (5.55,-.08) {$E_n$};
  \node[anchor=south west,text=ink] at (.10,5.10) {$\YLabel$};
}
\newcommand{\PlotBox}{%
  \path (-.75,-1.60) rectangle (7.00,5.85);
}
\newcommand{\MarkPoint}[1]{\fill[ink] (#1) circle (2.1pt);}

\pgfmathsetmacro{\hplot}{1} 
\pgfmathsetmacro{\cplot}{1} 
\pgfmathsetmacro{\epsplot}{0.8} 
\pgfmathsetmacro{\deltaplot}{0.10} 
\pgfmathsetmacro{\xzeroplot}{0} 
\pgfmathsetmacro{\Bplot}{1} 

\pgfmathdeclarefunction{sOfT}{1}{%
  \pgfmathparse{\epsplot+\deltaplot*#1}}

\pgfmathdeclarefunction{alphaOfT}{1}{%
  \pgfmathparse{2*(\epsplot+\deltaplot*#1)}}

\pgfmathdeclarefunction{ThetaOfT}{2}{%
  \pgfmathparse{#2+alphaOfT(#1)}}

\pgfmathdeclarefunction{sechPlot}{1}{%
  \pgfmathparse{1/cosh(#1)}}

\pgfmathdeclarefunction{eqThreeFourteen}{4}{%
  \pgfmathparse{
    (pi^2*\hplot)/(ThetaOfT(#1,#4)^2)
    *
    (sin(deg(pi*alphaOfT(#1)/ThetaOfT(#1,#4))))^2
    /
    ((sinh(pi*(#1+#2-#3)/ThetaOfT(#1,#4)))^2
    +(sin(deg(pi*alphaOfT(#1)/(2*ThetaOfT(#1,#4))))^2)^2)
  }}

\pgfmathdeclarefunction{eqThreeTwentyThree}{3}{%
  \pgfmathparse{
    4*\hplot*sOfT(#1)^2
    /
    ((#1+#2-#3)^2+sOfT(#1)^2)^2
  }}

\pgfmathdeclarefunction{eqThreeTwentyFive}{4}{%
  \pgfmathparse{
    (pi^4*\hplot*(#4)^2)/(ThetaOfT(#1,#4)^4)
    *
    (sechPlot(pi*(#1+#2-#3)/ThetaOfT(#1,#4)))^4
  }}

\pgfmathdeclarefunction{eqThreeTwentyEight}{2}{%
  \pgfmathparse{
    (pi^2*\cplot)/(6*ThetaOfT(#1,#2)^2)
  }}

\title{\boldmath Complex Time Evolution of Local Operator Quenches in 2D CFTs at Finite Temperature}

\author[a]{Junlong Chen}
\affiliation[a]{
Institute for Theoretical and Mathematical Physics, Lomonosov Moscow State University, 119991 
Moscow, Russia}

\emailAdd{junlong.chen.jc@gmail.com}

\abstract{We investigate the complex-time evolution of local operator quenches at finite temperature in two-dimensional conformal field theory, comparing the behavior in compact-circle system with infinite-line system. For compact circle, we derive the evolution pattern of total energy and global von Neumann entropy by analyzing the evolved density matrix. Using the projection principle, we find that in the late time limit, provided that the initial Gibbs ensemble possesses a unique vacuum, other states may briefly become dominant during the evolution, yet the system ultimately returns to the vacuum state. Taking the zero-temperature limit of the density matrix recovers the late time primary states as known results. For the infinite line, both the stress tensor and interval entropy exhibit distinct late-time decay behaviors. The thermal background contributions decay as $t^{-2}$, while the operator-induced stress tensor and its contribution to the interval entropy decays as $t^{-4}$. These results shed light on how the thermal background, spatial properties, and Euclidean damping collectively influence the evolution of local operator excitations.}

\begin{document}
\maketitle
\flushbottom

\section{Introduction}
Understanding how energy and quantum information propagate in a system following a local excitation is a fundamental problem in non-equilibrium dynamics. Quantum quenches provide a controllable setting for investigating the evolution of correlations and entanglement~\cite{Calabrese2006,Calabrese2007a}. While global quenches affect the entire system, local quenches introduce excitations in a localized region and allow us to study their subsequent evolution~\cite{Calabrese2007b}. One important example is the local operator quench: by introducing a specific local operator on an initial state, one can create an excitation at a chosen point with specific operator properties and track its subsequent evolution using quantities such as energy density and entanglement. In the context of conformal field theory (CFT), this setup connects dynamical problems to correlation functions, enabling the analytical study of certain non-equilibrium processes~\cite{Nozaki2014a,Nozaki2014b}.

The value of this approach lies in its sensitivity to the underlying theory. In two-dimensional rational CFTs, the structure of the operator spectrum is tightly constrained~\cite{Cardy1986}, and the increase in the entanglement entropy induced by a local primary operator is related to the operator's quantum dimension ~\cite{He2014}. In large-$N$ CFTs, by contrast, the Rényi entropy can display logarithmic growth~\cite{Caputa2014}. Complementary perspectives on entanglement propagation have emerged from holographic local quenches~\cite{Nozaki2013} and splitting or joining protocols formulated in terms of holographic quantum circuits~\cite{Shimaji2019}. These findings show that local-quench dynamics depends on the theory, the excitation protocol, and the observable under consideration. They therefore motivate exploring initial states and evolution schemes beyond vacuum unitary dynamics. 

A natural extension is to replace the vacuum with a finite-temperature state. A Gibbs ensemble contains pre-existing thermal excitations, which influence the subsequent evolution of the excitations introduced by the local operator. Both the finite spatial extent of a system and the temperature of its initial state can influence subsequent quench dynamics~\cite{Cardy2014,Sotiriadis2009}, while non-equilibrium CFT provides a broader framework for understanding energy transport and relaxation~\cite{Bernard2016}. For local operator excitations, finite temperature can produce width-dependent corrections to Rényi entropy in free-field examples and characteristic late-time entanglement behavior in holographic settings~\cite{Caputa2015a}. Universal corrections at second order in the excitation width can also be controlled by the stress tensor~\cite{David2016}. Local perturbations of thermofield double (TFD) states further connect these processes to mutual information and scrambling~\cite{Caputa2015b}.

The behavior of a local excitation also depends on spatial geometry and the quantity used to diagnose relaxation. Studies of fast and smooth quenches have illuminated universal scaling and momentum-space entanglement~\cite{Das2014,Alves2019}, while in massive scalar field theory, localized disturbances can produce intricate spatial dynamics on a compact geometry~\cite{Ageev2023}. Finite-volume free field systems can also exhibit random-matrix-like signatures in selected correlation-function diagnostics after local quenches~\cite{Ageev2026a}. Although these examples are not identical to a thermal CFT, they emphasize that a finite spectrum and the choice of observable may substantially influence the apparent relaxation process.

Related holographic studies have investigated thermalization and entanglement growth in strongly coupled systems~\cite{Balasubramanian2011,Liu2014}, providing a gravitational perspective on quantum many-body dynamics~\cite{Liu2020}. For local excitations, holographic complexity offers another way to characterize the response to a quench~\cite{Ageev2018}. Non-equilibrium local states in deformed holographic theories have also been used to probe correlation dynamics and chaotic signatures~\cite{Ageev2026b}. The scrambling and recovery of quantum information during inhomogeneous quenches of TFD states offer a further perspective~\cite{Goto2024}. Together, these studies illustrate that energy transport, entanglement, complexity, and information scrambling need not exhibit identical relaxation behavior.

Besides the initial state and spatial geometry, the evolution protocol itself can modify the dynamics. Complex-time evolution combines Lorentzian propagation with a Euclidean component: the former generates unitary evolution, while the latter changes the relative weights of different energy components. Complex spacetime metrics provide a geometric framework for connecting these two types of evolution~\cite{Kontsevich2021,Witten2021}. In CFTs, combining Euclidean and Lorentzian steps generated by uniform or nonuniform Hamiltonians can yield order-dependent entanglement dynamics~\cite{Mao2024}. Exact treatments of selected global and local joining quenches also reveal the effects of nonunitary damping on modular Hamiltonians, entanglement spectra, entanglement entropy, and energy density~\cite{Wen2024}. In suitable measurement settings, Euclidean filtering can further be interpreted as conditional dynamics
implemented through post-selection~\cite{Bai2026}.

A closely related vacuum protocol considers a local primary-operator excitation undergoing complex-time evolution in two-dimensional CFT~\cite{Bai2026}. On a spatial circle, the subsystem can approach the reduced state associated with the corresponding primary state, whereas the infinite-line behavior remains sensitive to the nonunitary protocol over the regime considered. These observations raise a question that the vacuum analysis does not address: when the initial state is thermal, can additional operator-induced transitions alter the dominant late-time state? Resolving this question requires examining the competition among thermally occupied input states, accessible output energies, and Euclidean filtering, as well as how this competition depends on spatial topology.

In this paper, we extend the vacuum complex-time evolution analysis to finite temperature initial states~\cite{Bai2026}. Specifically, we consider the Gibbs ensemble as the system's initial state, insert a local operator into the thermal density matrix to implement a local operator quench, and subsequently implement complex-time evolution. Additionally, noting that a Gibbs state can always be purified into a TFD state, we briefly outline the complex-time evolution of the purified TFD state.

We investigate both a spatial circle and an infinite line, as in the corresponding vacuum analysis~\cite{Bai2026}. For compact spaces, we find that if the initial Gibbs ensemble possesses a unique vacuum state, the system eventually relaxes to that vacuum state at late times. This occurs because when the vacuum is accessible through the local operator, transitions from excited input states to the vacuum contribute to the thermal ensemble. As time progresses, the Euclidean filter increasingly suppresses higher-energy states, allowing transitions with vacuum output to dominate over other transitions and ultimately dictate the late-time state. Conversely, if the initial system is simply the vacuum state, the conformal family resulting from the local operator's action may not include the vacuum state itself. In this scenario, the increasing Euclidean filter suppresses higher-energy states within the conformal family, causing the primary state to dominate at late times. Furthermore, throughout the system's evolution from the initial state to the late-time state, the dominant transition is consistently determined by the joint distribution defined by the density matrix. The dominant transitions throughout the evolution process all lie on the lower convex hull of the energy coordinate plot. Furthermore, our study of interval entropy not only reveals an exact relation between entanglement entropy, vacuum modular Hamiltonian, and relative entropy, but also provides estimates for the upper and lower bounds of interval entropy.

Regarding the infinite line, complex-time evolution reveals a distinct hierarchy in the late time decay of different contributions. The stress tensor contribution associated with the local operator decays as $t^{-4}$, while the thermal background contribution follows a slower $t^{-2}$ decay. Consequently, the operator-induced excitation becomes subleading at late times, with the energy density increasingly being governed by the thermal background. In the zero-temperature limit, the stress tensor reduces to the vacuum result obtained previously on the infinite line~\cite{Bai2026}. A similar hierarchy emerges in the interval entropy: the excess thermal contribution relative to the vacuum decays as $t^{-2}$, while the operator-dependent contribution captured by the stress tensor decays as $t^{-4}$.

These results highlight the interplay between thermal excitations, Euclidean filtering, and spatial geometry in determining the relaxation dynamics. On a compact circle, the discrete energy spectrum allows different operator-induced transitions to compete, giving rise to a nontrivial sequence of dominant states before the system reaches its late-time limit. On the infinite line, by contrast, the continuous spectrum gives rise to a different late-time behavior, with the local-operator contribution becoming progressively less significant than the thermal background. The compact space selection mechanism is illustrated through a two-transition model and the three-primary-state Ising CFT. More generally, the resulting dynamics depends on the structure of the initial ensemble and the transition channels allowed by the local operator.

The paper is organized as follows:

In \cref{2:Compact-evolution}, we consider CFT on a compact circle. Starting with the Gibbs ensemble, we analyze the density matrix and the time dependence of the total energy, the energies of individual transitions, and the global von Neumann entropy. We then apply the projection principle to determine the late-time state and investigate how dominant transitions change as the system evolves from the initial regime to late times. Finally, we provide estimates for the interval entropy on the compact circle.

In \cref{3:Infinite-evolution}, we consider CFT on an infinite line and study the evolution of energy, the stress tensor, and interval entropy under complex-time evolution. We then compare these results and estimates with the stress energy tensor and interval entropy in the thermal background.

In \cref{4:Discussion}, we summarize our findings and discuss future research directions.

Regarding the appendices, \cref{app:2channels} and \cref{app:ising} provide detailed calculations for the systems with two-channel states mentioned in the main text and for examples of Ising CFT with three primary states. \cref{app:largec} discusses two extended setups which modify the results mentioned in \cref{2:Compact-evolution}.

\section{Complex-Time Evolution on a Spatial Circle}
\label{2:Compact-evolution}
In this section, we consider a two-dimensional conformal field theory on a spatial circle of circumference $L$. The Hamiltonian generating time translations on the cylinder is given by
\begin{align}
    H_{\rm cyl}
    =\frac{2\pi}{L}
    \left(L_0+\bar L_0-\frac{c}{12}\right),
\end{align}
where $c$ is the central charge and the last term corresponds to the Casimir energy $E_{\rm c}=-\pi c/(6L)$. Throughout this section, we subtract the Casimir energy and use the shifted Hamiltonian
\begin{align}
    H = H_{\rm cyl}-E_{\rm c}
    =\frac{2\pi}{L}(L_0+\bar L_0).
    \label{eq:shifted-CFT-H}
\end{align}
So the Hamiltonian obeys
\begin{align}
 H\ket{0}&=0,
 &
 H\ket{n}&=E_n\ket{n},
 &
 E_n&\geq 0.
 \label{eq:spectrum-convention}
\end{align}
This shift has no effect on the normalized state, since it only introduces an overall factor in Euclidean evolution. The zero vacuum energy ensures that the Euclidean evolution operator has a non-increasing norm. This convention also avoids carrying a vacuum-energy constant in every subsequent formula.

\subsection{Thermal Complex-Time Local Quench}
The initial state we consider is described by a Gibbs ensemble at inverse temperature $B>0$,
\begin{align}
    \rho_B&=\frac{\ee^{-BH}}{Z(B)},
    &
    Z(B)&=\Tr\ee^{-BH}.
    \label{eq:thermal-state}
\end{align}
A locally excited thermal state is prepared by inserting a regulated local operator $\cO(x_0)$ at time $t=0$. The subsequent complex-time evolution combines Lorentzian evolution over a time interval $t$ and a Euclidean evolution over a time interval $\delta t$. Before constructing the corresponding density matrix, we briefly recall two complementary interpretations of complex-time evolution ~\cite{Bai2026}. For a system with Hamiltonian $H$ and initial density matrix $\rho_0$, its Lorentzian evolution is unitary,
\begin{align}
    \rho(t)=\ee^{-iHt}\rho_0 \ee^{iHt}.
\end{align}

A simple realization of complex-time evolution is obtained by considering the complex metric
\begin{align}
    ds^2&=-(1-i\delta)^2dt^2+dx^2,
    &
    \delta &\geq 0,
    \label{eq:complex-metric}
\end{align}
which effectively corresponds to the replacement
$t\rightarrow(1-i\delta)t$. In terms of the density matrix, this gives
\begin{align}
    \rho(t)=
    \frac{\ee^{-iHt}\ee^{-\delta Ht} \rho_0 \ee^{-\delta Ht}\ee^{iHt}}{\Tr\!\left(\ee^{-2\delta Ht}\rho_0\right)}.
    \label{eq:complex-time-evolution}
\end{align}
Thus, the evolution may be viewed as a combination of ordinary Lorentzian
evolution and a non-unitary Euclidean evolution generated by
$\ee^{-\delta Ht}$.

The same evolution also admits a measurement-based interpretation through post-selection ~\cite{Bai2026}. After introducing an ancillary two-level system and a unitary interaction
\begin{align}
    U_S=\ee^{-i\mu J_S\otimes\sigma_x},
\end{align}
post-selecting the ancilla in the state $|+\rangle$ induces an effective
operator on the original system,
\begin{align}
    K=\langle +|U_S|+\rangle=\cos(\mu J_S).
\end{align}
Choosing the interaction such that
\begin{align}
    K=\ee^{-\delta H\Delta t},
\end{align}
a single post-selected step reproduces a Euclidean evolution over the
interval $\delta\Delta t$. Repeating the procedure $n$ times and identifying
$t=n\Delta t$ yields exactly \cref{eq:complex-time-evolution}.
The two constructions therefore provide geometric and measurement-based
interpretations of the same non-unitary dynamics.

To separate the Lorentzian and Euclidean contributions in the density matrix, we combine the local-quench regulator $\epsilon$ and the Euclidean evolution time $\delta t$ into a single parameter. Define $s(t)$ and $\alpha(t)$ by 
\begin{align}
 s(t)&=\epsilon+\delta t,
 &
 \alpha(t)&=2s(t)=2\epsilon+2\delta t,
 &
 \delta&\geq0.
 \label{eq:alpha-def}
\end{align}
The parameter $\epsilon>0$ is the local-quench regulator~\cite{Nozaki2014a,He2014}. This regulator introduces a finite Euclidean separation between operator insertions, removing the short-distance singularity associated with coincident operator insertions for $B>0$ and $\alpha>0$. However, the absolute post-selection success probability depends on the choice of regulator and the normalization of the Kraus operator, and therefore cannot be regarded as a regulator-independent observable. 

At time $t$ during complex-time evolution, the normalized density matrix can be expressed as
\begin{align}
 \rho_{B,\cO}(t)
 &=\frac{
 \ee^{-i(1-i\delta)tH} \ee^{-\epsilon H}
 \cO(x_0)\ee^{-BH}\cO^\dagger(x_0)
 \ee^{-\epsilon H} \ee^{i(1+i\delta)tH}
 }{\cQ_{\cO}(B,\alpha)}
 \notag \\ 
 &=
 \frac{
 \ee^{-i tH}\ee^{-\frac{\alpha}{2}H}
 \cO(x_0) \ee^{-BH} \cO^\dagger(x_0)
 \ee^{-\frac{\alpha}{2}H}\ee^{i tH}
 }{\cQ_{\cO}(B,\alpha)}.
 \label{eq:master-density}
 \\
 \cQ_{\cO}(B,\alpha)
 &=
 \Tr\!\left(
 \ee^{-\alpha H}\cO\ee^{-BH}\cO^\dagger
 \right).
 \label{eq:master-normalization}
\end{align}
The factor $Z(B)^{-1}$ associated with the initial Gibbs ensemble cancels between the numerator and the denominator. As shown in \cref{eq:master-density}, the ordinary Lorentzian evolution serves as the conjugation by a unitary operator, while the Euclidean factors $\ee^{-\alpha H}$ act as an energy filter, which suppresses higher-energy components. The denominator $\cQ_{\cO}(B,\alpha)$ ensures that the resulting density matrix remains normalized.

This normalization factor also has several useful interpretations. For a CFT on a compact circle, it can be expressed as a torus two-point function. It also serves as a generating function for input and output energies. Furthermore, once a reference normalization is fixed, it determines the relative success probability of the Euclidean filtering process. These interpretations of the normalization factor are discussed in subsequent sections.

In the vacuum protocol studied in Ref.~\cite{Bai2026}, the compact-space results are recovered by first taking the zero-temperature limit $B \to \infty$.  In this limit, the initial Gibbs ensemble $\ee^{-BH}/Z(B)$ reduces to the vacuum $\ketbra{0}{0}$, and \cref{eq:master-density} reduces to the pure local-operator state evolved with the complex time $t-\ii\delta t$. On a finite circle, the Euclidean factor then suppresses descendants with higher energy in the conformal family of $\cO$, so that a primary insertion approaches the corresponding primary state.  However, the finite-temperature problem is structurally different because the Gibbs state contains excited input states, and the local operator $\cO$ induces transitions from these states to lower-energy states. As a result, even an initially Boltzmann-suppressed component may eventually dominate once the contributions from high-energy output states have been sufficiently suppressed. This possibility introduces a qualitatively different late-time behavior from that of the vacuum protocol.

To make the effect of this filtering more explicit, we factor out the unitary part of the evolution and introduce the positive operator that controls the relative weights of the different energy components. Define
\begin{align}
 X_{B,\alpha}
 &=\ee^{-\frac{\alpha}{2}H}\cO\ee^{-\frac{B}{2}H},
 &
 M_{B,\alpha}
 &=X_{B,\alpha}X_{B,\alpha}^{\dagger}.
 \label{eq:X-factorization}
\end{align}
Based on this definition, the density matrix \cref{eq:master-density} and the corresponding normalization factor \cref{eq:master-normalization} are then written as
\begin{align}
 \rho_{B,\cO}(t)
 &=\ee^{-\ii tH}
 \frac{M_{B,\alpha}}{\Tr M_{B,\alpha}}
 \ee^{\ii tH},
 &
 \cQ_{\cO}(B,\alpha)&=\Tr M_{B,\alpha}.
 \label{eq:M-density}
\end{align}
By construction, $M_{B,\alpha}$ is positive semidefinite. The real-time factors only act by unitary conjugation, but do not affect the spectrum of the density matrix, the von Neumann entropy of the full density matrix, and the output-energy distribution. The evolution of these quantities is therefore governed by the positive operator $M_{B,\alpha}$.

The effect of this Euclidean filtering depends on the spatial structure of the system. On a finite circle, the spectrum is discrete and the Euclidean filter $\ee^{-\alpha H}$ eventually selects the lowest accessible energy level.  On the infinite line, the spectrum above the vacuum is continuous, and the same Euclidean filter produces algebraic narrowing rather than projection onto an isolated eigenstate. It is therefore important to distinguish these two mechanisms because conclusions based on finite-volume energy gaps may not be valid when the thermodynamic limit is taken first.

\subsection{Exact spectral dynamics and conditional thermodynamics}
In the previous section, we established the structure of the evolved density matrix at time $t$. In order to further understand the filtering mechanism during the evolution, in this section, we now focus on the density matrix in the energy eigenbasis of the Hamiltonian. We first define the operator $A(B)$ that includes both the initial thermal component and the local operation:
\begin{align}
    A(B)&=\cO\ee^{-BH}\cO^\dagger.
\end{align}
Then, we can express the density matrix \cref{eq:master-density} in a form that separates the Euclidean filtering from the real-time unitary evolution by substituting $A(B)$:
\begin{align}
 \rho_{B,\cO}(t)
 &= \frac{\widetilde\rho(t)}{\Tr\!\left(
 \widetilde\rho(t)
 \right)} 
 = 
 \frac{
 \ee^{-i tH}\ee^{-\frac{\alpha}{2}H}
 A(B)
 \ee^{-\frac{\alpha}{2}H}\ee^{i tH}
 }{\cQ_{\cO}(B,\alpha)}, \\
 \cQ_{\cO}(B,\alpha)
 &=
 \Tr\!\left(
 \ee^{-\alpha H} A(B)
 \right).
\end{align}
From this expression, it is clear that the operator $A(B)$ determines which energy transitions are accessible from the initial Gibbs ensemble, the Euclidean factor determines the level of suppression during evolution, while the unitary operator represents the real-time evolution. Let $\cO_{nm}=\bra{n}\cO\ket{m}$ be the matrix element of $\cO$, and the matrix element of $A(B)$ is:
\begin{align}
 A_{nn'}(B)
 &=\sum_m \ee^{-BE_m} \bra n\cO \ket m \bra m\cO^{\dagger} \ket {n'}
 \notag \\
 &=\sum_m \ee^{-BE_m}\cO_{nm}\cO_{n'm}^{*}.
 \label{eq:A-matrix}
\end{align}
The matrix element of the evolved density matrix can be obtained by inserting complete sets of energy eigenstates into \cref{eq:master-density}:
\begin{align}
 \rho_{nn'}(t)
 &=
 \frac{
 \ee^{-\frac{\alpha}{2}(E_n+E_{n'})}
 \ee^{-i t(E_n-E_{n'})}
 A_{nn'}(B)
 }{
 \cQ(B,\alpha)
 },
 \label{eq:rho-energy-basis}
 \\
 \cQ(B,\alpha)
 &=\sum_{n,m}
 \ee^{-\alpha E_n-BE_m}
 \absq{\cO_{nm}}
 =\sum_n \ee^{-\alpha E_n}A_{nn}(B).
 \label{eq:Q-spectral}
\end{align}
\cref{eq:Q-spectral} indicates how the initial thermal distribution and the subsequent Euclidean filtering act together. Each allowed transition from an input state $\ket{m}$ to an output state $\ket{n}$ contributes to the normalization with a weight determined by three factors: the transition amplitude $\absq{\cO_{nm}}$, the initial suppression $\ee^{-BE_m}$ and the Euclidean filtering $\ee^{-\alpha E_n}$.

The probability of obtaining $E_n$ as the output energy is
\begin{align}
 p_n(B,\alpha)
 &=
 \frac{
 \ee^{-\alpha E_n}A_{nn}(B)
 }{
 \sum_k\ee^{-\alpha E_k}A_{kk}(B)
 },
 \label{eq:output-probability}
\end{align}
so that the output filter is a Gibbs-like distribution with respect to $E_n$, while the factors $A_{nn}(B)$ encode the thermal input and all operator-selection rules. For any two levels with non-zero populations, \cref{eq:output-probability} gives the  exact ratio
\begin{align}
 \frac{p_n}{p_k}
 &=\frac{A_{nn}(B)}{A_{kk}(B)}
 \ee^{-\alpha(E_n-E_k)}.
 \label{eq:population-ratio}
\end{align}
Therefore, energy eigenstates with small eigenvalues very soon become dominant as they evolve over complex time. 

To understand how this spectral selection affects the evolution of physical observables, particularly the total energy of the system, we then differentiate the normalized density matrix with respect to time. Denote $\rho(t)$ and $\widetilde\rho(t)$ as normalized and unnormalized density matrices respectively for notational simplicity. Since $\dot\alpha=2\delta$, the non-linear evolution equation is expressed as
\begin{align}
 \frac{\dd\rho}{\dd t}
 &=\frac{1}{\cQ^2}(\dot{\widetilde\rho} \cQ - \widetilde\rho \dot{\cQ})
 \nonumber\\
 &=\frac{1}{\cQ}(-i[H,\widetilde\rho]-\delta\{H,\widetilde\rho\})
 +\frac{\widetilde\rho}{\cQ} \cdot 2\delta \braket{H}_{\rho}
 \nonumber\\
 &=-i[H,\rho]-\delta\{H,\rho\}
 +2\delta\braket{H}_{\rho}\rho
 \nonumber\\
 &=-i[H,\rho]
 -\delta\bigl\{H-\braket{H}_{\rho},\rho\bigr\}.
 \label{eq:nonlinear-flow}
\end{align}
This equation separates two distinct mechanisms contributing to the dynamics. The commutator term describes the normal unitary evolution, while the anti-commutator term indicates the effect of Euclidean filtering. The nonlinearity is the normalization appropriate to a conditioned trajectory; it should not be confused with a linear trace-preserving Lindblad evolution.  For an arbitrary observable $Y$ one obtains
\begin{align}
 \frac{\dd}{\dd t}\braket{Y}
 &=\ii\braket{[H,Y]}
 -\delta\left(
 \braket{\{H,Y\}}-2\braket{H}\braket{Y}
 \right).
 \label{eq:observable-flow}
\end{align}
Taking $Y=H$ gives an exact monotonicity relation,
\begin{align}
 \frac{\dd}{\dd t}\braket{H}
 &=\Tr(H\dot\rho)
 \nonumber\\
 &=-2\delta\braket{H^2}
 +2\delta\braket{H}^2
 \nonumber\\
 &=-2\delta\Var_{\rho}(H)
 \leq0.
 \label{eq:energy-monotonicity}
\end{align}
Thus, the total energy is expected to decrease continuously, and for $\delta >0$, the energy expectation becomes stationary only when its variance vanishes, which requires the density matrix to have support within a single energy eigenspace.  In the energy basis the same statement appears as the replicator equation. Differentiating \cref{eq:output-probability} with respect to $t$ gives
\begin{align}
 \dot p_n
 &=-2\delta\bigl(E_n-\braket{H}\bigr)p_n.
 \label{eq:replicator}
\end{align}
Levels below the instantaneous mean $\braket{H}$ gain relative weight, while levels above it lose relative weight. The Euclidean filtering thus continuously redistributes probability towards states with lower energy, providing an explanation for the monotonic decrease of $\braket{H}$ from a different perspective. 

The global von Neumann entropy, however, has no analogous monotonicity theorem.  To see this, consider a density matrix that is diagonal in the energy basis. Differentiating $S = -\sum_n(p_n \log p_n)$ with respect to $t$ gives:
\begin{align}
 \dot S
 &=2\delta\Cov(E,\log p).
 \label{eq:entropy-flow}
\end{align}
Consequently, the entropy may either increase or decrease during the evolution, depending on how the probabilities are distributed among the energy levels. For example, if the initial distribution is strongly concentrated on higher-energy states, the suppression of those states may initially produce a more balanced distribution and hence an increase in entropy. Further filtering subsequently concentrates the probability on lower-energy states, leading instead to an entropy decrease. 

For a compact circle, the complex-time evolution process involves two distinct energy variables: the initial state with energy $E_m$ and the output state with energy $E_n$. The normalization is a two-variable cumulant-generating function. Since the local operator serves as a connection between different energy levels, it is important to understand the relationship between these two energies. However, this information is already contained in the normalization factor $\cQ(B,\alpha)$ introduced earlier. To make this connection explicit, we define the allowed transition $\ket{m} \to \ket{n}$ with the normalized weight
\begin{align}
 \cP_{n\leftarrow m}(B,\alpha)
 &=
 \frac{
 \ee^{-\alpha E_n-BE_m}
 \absq{\cO_{nm}}
 }{\cQ(B,\alpha)}.
 \label{eq:joint-transition-probability}
\end{align}
This defines a joint probability distribution for the input and output energies, conditioned on the local operation and the Euclidean filtering outcome. The initial Boltzmann factor determines the thermal weight of the input state, the matrix element of $\cO$ determines the allowed transition, and the output Euclidean factor assigns the corresponding filtering weight. Summing over the input energy reproduces the output probability $p_n$, while summing over the output energy gives the conditioned input-energy distribution.

The normalization factor therefore serves as a generating function for the joint energy statistics. In particular, its logarithmic derivatives with respect to the two Euclidean parameters give the corresponding conditional mean energies,
\begin{align}
 -\partial_{\alpha}\log\cQ
 &=\braket{E_{\rm out}}
 =\frac{1}{\cQ} \sum_n E_n e^{-\alpha E_n} \sum_m e^{-BE_m} \absq{\cO_{nm}},
 \\
 -\partial_B\log\cQ
 &=\braket{E_{\rm in}}
 =\frac{1}{\cQ} \sum_m E_m e^{-B E_m} \sum_n e^{-\alpha E_n} \absq{\cO_{nm}}.
 \label{eq:first-derivatives-Q}
\end{align}
The parameter $B$ controls the weight of the input energies while $\alpha$ controls the weight of the output energies. Furthermore, the second derivative of $\log\cQ$ provides information about their statistical fluctuations and correlations:

\begin{align}
 \partial_{\alpha}^{2}\log\cQ
 &=\frac{1}{\cQ}
 \sum_{n,m}E_n^2
 e^{-\alpha E_n-BE_m}\absq{\cO_{nm}}
 -\braket{E_{\rm out}}^2
 =\Var(E_{\rm out}),
 \\
 \partial_B^{2}\log\cQ
 &=\frac{1}{\cQ}
 \sum_{n,m}E_m^2
 e^{-\alpha E_n-BE_m}\absq{\cO_{nm}}
 -\braket{E_{\rm in}}^2
 =\Var(E_{\rm in}),
 \label{eq:second-derivatives-Q}
 \\
 \partial_{\alpha}\partial_B\log\cQ
 &=\Cov(E_{\rm out},E_{\rm in}).
 \label{eq:cross-derivative-Q}
\end{align}

These relations show that the Hessian of $\log\cQ$ is therefore a covariance matrix of the input and output energies. The positive semidefinite property of this matrix then imposes the following constraint on their covariance:
\begin{align}
 \Cov(E_{\rm out},E_{\rm in})^2
 &\leq
 \Var(E_{\rm out})\Var(E_{\rm in}).
 \label{eq:covariance-bound}
\end{align}
These results show that the normalization factor $\cQ(B,\alpha)$ encodes not only the mean energies. Higher derivatives generate higher joint cumulants, and the entire conditional energy statistics are extracted from a single Euclidean correlation function.

The joint distribution in \cref{eq:joint-transition-probability} also obeys a detailed fluctuation relation and thus implies how a local operation transfers energy between different eigenstates. For a Hermitian $\cO$, we have $\absq{\cO_{nm}}=\absq{\cO_{mn}}$, and the probability of a transition and its reverse depend only on the corresponding energies and parameters $B$ and $\alpha$:
\begin{align}
 \frac{\cP_{n\leftarrow m}}{\cP_{m\leftarrow n}}
 &=\exp\!\left[(B-\alpha)(E_n-E_m)\right].
 \label{eq:detailed-fluctuation}
\end{align}
Denoting the energy transfer as $\Delta E=E_n-E_m$, we can sum all allowed transitions, which gives
\begin{align}
 \left\langle
 \ee^{-(B-\alpha)\Delta E}
 \right\rangle
 &=1.
 \label{eq:integral-fluctuation}
\end{align}
Applying Jensen's inequality to this relation, we obtain the relation between the amount of transferred energy and the Euclidean filtering time:
\begin{align}
 (B-\alpha)\braket{\Delta E}
 &\geq0.
 \label{eq:mean-transfer-sign}
\end{align}
\cref{eq:mean-transfer-sign} therefore implies that the mean energy transfer is non-negative for $\alpha<B$ and non-positive for $\alpha>B$.  At the point $\alpha=B$ the transition distribution is invariant under $n\leftrightarrow m$, every odd cumulant of $\Delta E$ vanishes, and $\braket{E_{\rm out}}=\braket{E_{\rm in}}$. Therefore, if $B>2\epsilon$ is fixed and $\delta>0$, then at the early stage of complex time evolution, the dominant transition would be the one that passes from the lower energy state to the higher energy state or having zero energy transfer for some specific examples. After the point $\alpha=B$, transitions which pass from higher energy to lower energy take over. Note that none of these statements requires the output to be a mixture of the vacuum and the state $\ket{\cO}$.

This change in the average energy transfer does not contradict the monotonic decrease in the conditional mean output energy $\braket{H}$ derived earlier. The former compares the input and output energies within the conditioned transition ensemble, whereas the latter describes how the output energy expectation changes as the Euclidean filtering proceeds.

The difference between $\alpha$ and $B$ also plays an important role in determining energy transfer. To make this dependence explicit, we first change the variables $\alpha$ and $B$ to $y$ and $\Theta$ as follows:
\begin{align}
 y&=\alpha-B,
 &
 \Theta&=\alpha+B.
 \label{eq:y-Theta}
\end{align}
In this parameterization, $\Theta$ fixes the combined Euclidean weighting of the input and output energies, while $y$ measures the imbalance between them. At fixed $\Theta$, the variable $y$ acts as a source conjugate to energy transfer. For a Hermitian local operator, the symmetry $\cQ(B,\alpha)=\cQ(\alpha,B)$ implies that
$\log \cQ(\Theta,y)$ is an even function of $y$. Differentiating with respect to $y$ gives the mean energy transfer and its associated fluctuations:
\begin{align}
 \partial_y\log\cQ
 &=-\frac12(\braket{E_{\rm out}}-\braket{E_{\rm in}})
 =-\frac12\braket{\Delta E},
 \label{eq:dylogQ}
 \\
 \partial_y^2\log\cQ&=-\frac12\partial_y\braket{\Delta E}
 =\frac14\Var(\Delta E).
 \label{eq:dy2logQ}
\end{align}

Since the variance is non-negative, Eq.~\eqref{eq:dy2logQ} shows that, at fixed $\Theta$, the mean energy transfer is a monotonically non-increasing
function of $y$. More precisely, its rate of change is determined by the fluctuations of the energy transfer itself.

The results of this section reveal several complementary aspects of complex-time evolution. The Euclidean filtering continuously redistributes the output populations toward lower energies, leading to a monotonic decrease in the conditional mean output energy. The global entropy, however, need not decrease monotonically, since its evolution depends on the detailed distribution of probabilities. Meanwhile, for a Hermitian local operator,
the fluctuation relation shows that the relative preference between a transition and its reverse changes as $\alpha$ crosses $B$. These properties describe different aspects of the same conditioned dynamics, and together they provide a statistical picture of how the system evolves.

\subsection{Finite-volume Selection and Operator Transition Hull}
\label{2.3:Finite-vol-selection}
In this section, we turn our attention to analyzing, within a compact space, whether individual transitions may become dominant during the complex-time evolution, at what point in the evolution they become dominant, and which state is dominant at  the late time.

We begin by determining the late-time state. As the filtering parameter $\alpha$ increases during complex time evolution, contributions from higher output energies become exponentially suppressed relative to those from lower energies. However, the lowest energy survives only if it is accessible through the local operator acting on the initial thermal ensemble.

This late-time selection is formulated by a projection principle. Let $\Pi_{E}$ denote the spectral projector onto the eigenspace with energy $E$, and let $E_*$ be the lowest energy for which the corresponding eigenspace has non-zero support in $A(B)$, namely
\begin{align}
 \Pi_{E_*}A(B)\Pi_{E_*}\neq0.
 \label{eq:accessible-lowest}
\end{align}
Here, $E_*$ indicates the lowest output energy that can be accessed by a local operation. To determine the late-time result, we express the operator $M_{B,\alpha}$ as a sum over energy eigenspaces. Assuming that the eigenspace of $E_*$ is isolated and finite-dimensional, we have
\begin{align}
 M_{B,\alpha}
 &=\sum_{E,E'}
 \ee^{-\frac{\alpha}{2}(E+E')}
 \Pi_EA(B)\Pi_{E'}.
 \label{eq:app-M-projectors}
\end{align}

As $\alpha \to \infty$, every term with $E+E'>2E_*$ vanishes exponentially. After normalization, only the projection of $A(B)$ onto the lowest accessible eigenspace remains. Therefore, the normalized density matrix approaches the following limiting state:

\begin{align}
 \rho_{B,\cO}(t)
 &\underset{\alpha\to\infty}{\longrightarrow}
 \frac{\Pi_{E_*}A(B)\Pi_{E_*}}
 {\Tr(\Pi_{E_*}A(B))}.
 \label{eq:general-projection-limit}
\end{align}
This result indicates that the Euclidean evolution selects the lowest accessible energy eigenspace, while the local operator determines which eigenspace is accessible at the start. The real-time evolution $\ee^{itH}$, on the other hand, does not change the limiting state, since all states within the selected eigenspace have the same energy. If the lowest accessible energy level is non-degenerate, the evolved state approaches the corresponding pure energy eigenstate. If the level is degenerate, the limit state retains the normalized positive matrix induced by $A(B)$ within that degenerate eigenspace.

For a full Gibbs ensemble at finite temperature $B$, the vacuum accessibility is examined directly by calculating the corresponding diagonal matrix element of $A(B)$:
\begin{align}
 A_{00}(B)
 &=\bra{0}\cO\ee^{-BH}\cO^\dagger\ket{0}
 =\left\|\ee^{-\frac{B}{2}H}\cO^\dagger\ket{0}\right\|^2.
 \label{eq:A00-norm}
\end{align}
Whenever $\cO^\dagger\ket{0}$ is a non-zero regulated state, $A_{00}(B)>0$, meaning that the vacuum is accessible. Since the vacuum is also the lowest energy state of the Hamiltonian, the late-time limit is therefore
\begin{align}
 \rho_{B,\cO}(t)
 &\underset{\alpha\to\infty}{\longrightarrow}
 \ketbra{0}{0}.
 \label{eq:vacuum-late-limit}
\end{align}
Thus, for a finite-volume system with a unique vacuum and a full Gibbs ensemble, the Euclidean filtering ultimately selects the vacuum, provided that the local operator has non-zero vacuum accessibility.

However, this vacuum-selection result is based on several assumptions about the initial ensemble and the discrete energy spectrum. In a charge-projected ensemble or a superselection sector, the input states required to access the vacuum may be absent. A degenerate vacuum leads to a late-time state supported on a multi-dimensional ground state subspace rather than a unique vacuum projector. Similarly, in a non-compact theory where the spectrum accumulates at zero, the discrete spectral projection argument is not applicable. Subject to these qualifications, the finite temperature protocol selects the vacuum state compared with the vacuum protocol, which selects the primary state associated with the local operator.

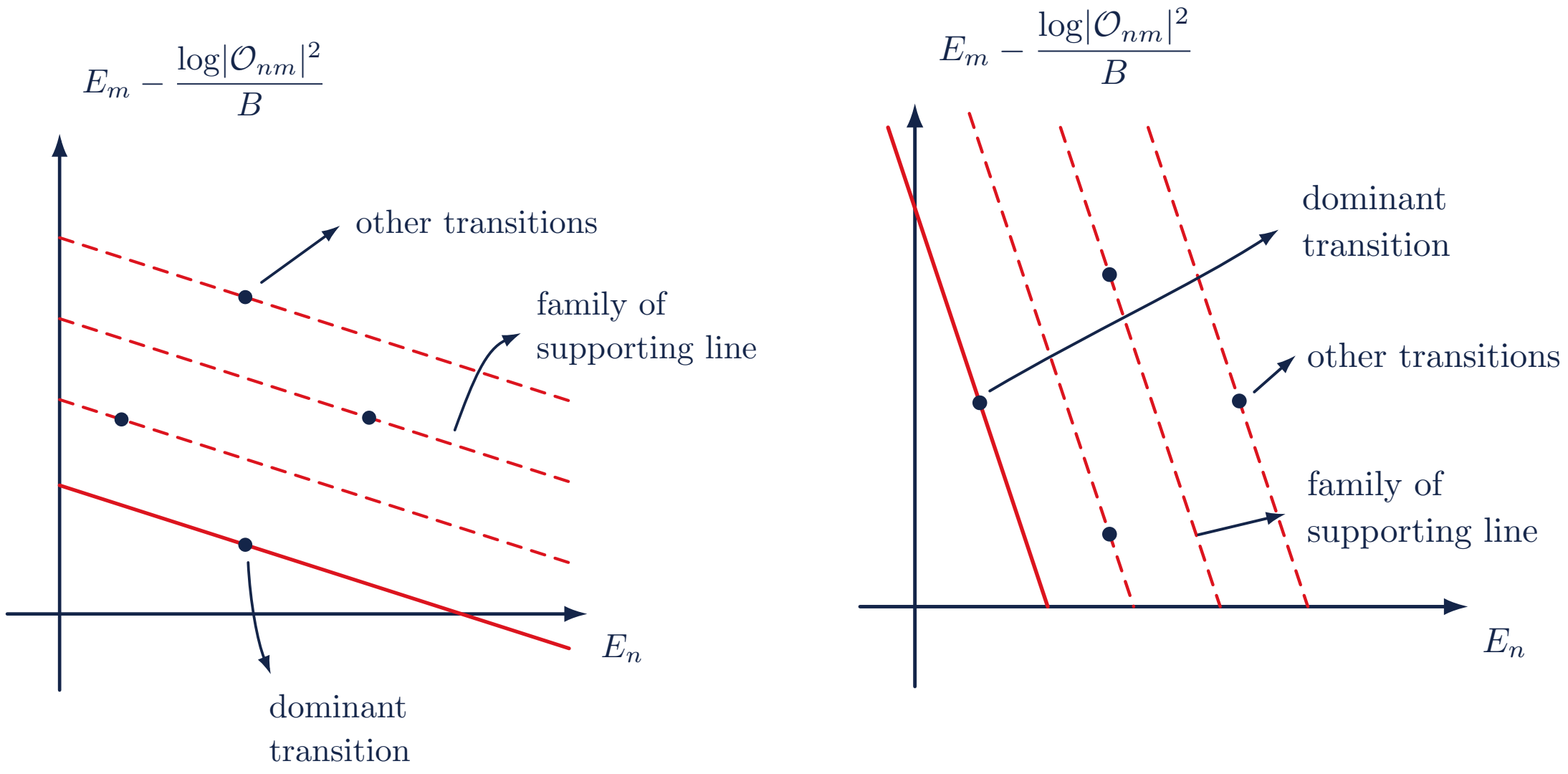
\begin{figure}[htbp]
\centering
\resizebox{0.48\linewidth}{!}
{%
\begin{tikzpicture}
  \PlotBox
  \Axes
  \draw[family] (0,3.95)--(5.35,2.238);
  \draw[family] (0,3.10)--(5.35,1.388);
  \draw[family] (0,2.25)--(5.35,.538);
  \draw[support] (0,1.35)--(5.35,-.362);
  \MarkPoint{1.95,.726}
  \MarkPoint{.65,2.042}
  \MarkPoint{3.25,2.060}
  \MarkPoint{1.95,3.326}
  \draw[callout] (2.12,3.48)--(2.95,4.08);
  \node[annotation,anchor=west] at (3.05,4.12)
    {other transitions};
  \draw[callout] (4.15,1.93)
    .. controls (4.35,2.48) and (4.48,2.78) .. (4.85,2.95);
  \node[annotation,anchor=west] at (4.95,3.00)
    {family of\\supporting line};
  \draw[callout] (1.98,.54)
    .. controls (2.00,.12) and (2.08,-.30) .. (2.22,-.64);
  \node[annotation,anchor=north west] at (2.14,-.78)
    {dominant\\transition};
\end{tikzpicture}
}%
\hfill%
\resizebox{0.48\linewidth}{!}
{%
\begin{tikzpicture}
  \PlotBox
  \Axes
  \draw[support] (-0.269333,4.80)--(1.330667,0);
  \draw[family] (0.545333,4.94)--(2.192000,0);
  \draw[family] (2.336667,4.80)--(3.936667,0);
  \draw[family] (1.458667,4.80)--(3.058667,0);
  \MarkPoint{1.95,.726}
  \MarkPoint{.65,2.042}
  \MarkPoint{3.25,2.060}
  \MarkPoint{1.95,3.326}
  \draw[callout] (.75,2.16)
    .. controls (1.75,2.75) and (2.75,3.20) .. (3.65,3.78);
  \node[annotation,anchor=west] at (3.82,3.87)
    {dominant\\transition};
  \draw[callout] (3.40,2.15)--(3.82,2.52);
  \node[annotation,anchor=west] at (3.87,2.52)
    {other transitions};
  \draw[callout] (2.84,.72)--(3.72,.93);
  \node[annotation,anchor=west] at (3.87,.97)
    {family of\\supporting line};
\end{tikzpicture}
}
\caption{Support line movement on the right half plane. Each point on the right half plane represents an accessible channel, and the dominant channel is the point that minimizes the scalar product with the point ($\alpha$, B). Since $\alpha = 2\varepsilon+2\delta t$, the dominant channel changes during the complex-time evolution process.  \label{fig:1}}
\end{figure}

This difference suggests that the zero-temperature limit and the Euclidean late-time limits do not commute. If the Euclidean late-time limit is taken first,
\begin{align}
 \lim_{B\to\infty}\lim_{\alpha\to\infty}
 \rho_{B,\cO}
 &=\ketbra{0}{0}.
 \label{eq:limits-order-one}
\end{align}
On the other hand, taking $B\to\infty$ first projects the initial Gibbs ensemble onto the vacuum before the local operator acts. The resulting state is the pure state created by acting with $\cO$ on the vacuum. For a finite circle, the Euclidean filter then selects the lowest energy component, which is the primary state when $\cO$ is a primary operator
\begin{align}
 \lim_{\alpha\to\infty}\lim_{B\to\infty}
 \rho_{B,\cO}
 &=\ketbra{\cO}{\cO}.
 \label{eq:limits-order-two}
\end{align}
Although the projection principle determines the late-time state, it does not imply how the thermal system approaches this late-time limit. Other energy eigenstates may become important at intermediate times, depending on the energy spectrum and the selection rules of the local operator. To determine which transition dominates during the evolution, we return to the joint transition weight introduced in \cref{eq:joint-transition-probability}. Each non-zero matrix element of $\cO$ defines a possible transition $m\to n$, with unnormalized weight
\begin{align}
 W_{n\leftarrow m}
 &=\cQ(B,\alpha) \cP_{n\leftarrow m} = \absq{\cO_{nm}}
 \exp\!\left[-\alpha E_n-BE_m\right].
 \label{eq:channel-weight}
\end{align}
This expression shows that the importance of a transition is determined by three aspects: the thermal suppression of its input energy, the Euclidean suppression of its output energy, and the magnitude of the operator matrix element. As $\alpha$ increases at fixed $B$, these contributions compete, allowing the relative ordering of different transition weights to change over time. 
At intermediate time $t$, the dominant transition has the highest weight among all other transitions. The competition between transitions is described geometrically in terms of the following family of supporting lines
\begin{align}
    \alpha E_n + B(E_m - \frac{\log\absq{\cO_{nm}}}{B}) &= C.
    \label{eq:supporting-lines}
\end{align}
In the plane with all allowed transitions represented as coordinates $(E_n, E_m - \log\absq{\cO_{nm}}/{B})$, \cref{eq:supporting-lines} defines a family of supporting lines with slope $-\alpha/B$ and y-intercept $C/B$. At an intermediate time $t$, the dominant transition is the point that minimizes $C$, and hence should lie on the lower convex hull of the accessible transition points. The evolution can then be visualized as the rotation of this supporting line. As $\alpha = 2\epsilon + 2\delta t$ increases, the slope $r=-\alpha/B$ decreases, causing the supporting line to rotate and select successive dominant transitions along the lower convex hull. For a full Gibbs ensemble with an accessible unique vacuum, this sequence eventually terminates at the vacuum state. This geometric picture of the evolving dominant transition is illustrated in Figure~\ref{fig:1}.

A simple example arises when the competition is restricted to two transitions connecting the vacuum $\ket{0}$ and the primary state $\ket{\cO}$. Taking the vacuum energy to be zero and denoting the primary energy by $E_{\cO}$, these two transitions are represented by the points
\begin{align}
 (E_n,E_m - \frac{\log\absq{\cO_{nm}}}{B})&=(E_{\cO},-\frac{\log\absq{\cO_{\cO0}}}{B}),
 \nonumber\\
 (E_n,E_m - \frac{\log\absq{\cO_{nm}}}{B})&=(0,E_{\cO}-\frac{\log\absq{\cO_{0\cO}}}{B}).
 \label{eq:vac-primary-points}
\end{align}
For a mixed state described by a Gibbs ensemble, it contains transitions other than the two described above. To examine whether an additional transition from $E_m$ to $E_n$ can become dominant, we assume a Hermitian operator $\cO$ and consider the condition
\begin{align}
 E_n+E_m- \frac{\log\absq{\cO_{nm}}}{B}&> E_{\cO}-\frac{\log\absq{\cO_{\cO0}}}{B}.
 \label{eq:pair-gap-condition}
\end{align}
If this is satisfied, then this transition is separated from the vacuum-primary boundary, which means this transition is not the dominant one during the evolution. If this condition is violated, then this transition crosses the relevant lower envelope, and the evolution passes through an intermediate regime in which this transition becomes dominant. If the equality condition is satisfied, then at $\alpha=B$ this transition has the same weight as the other two vacuum-primary transitions.

Suppose that the only relevant transitions are those connecting the vacuum $\ket{0}$ and the primary state $\ket{\cO}$, and assume the local operator is Hermitian. Then $\absq{\cO_{0\cO}} = \absq{\cO_{\cO0}}$. The relative weight of the two transitions depends only on the parameter $\xi$, which is defined as
\begin{align}
 \xi&=E_{\cO}(\alpha-B).
 \label{eq:xi-def}
\end{align}
With these two transitions contributing to the output state, the normalized evolved density matrix reduces to the following form
\begin{align}
 \rho
 &=
 p_{\cO}\ketbra{\cO}{\cO}
 +p_0\ketbra{0}{0},
 \label{eq:binary-density}
 \\
 p_{\cO}
 &=\frac{1}{1+\ee^{\xi}},
 &
 p_0&=\frac{1}{1+\ee^{-\xi}}.
 \label{eq:binary-probabilities}
\end{align}
The two transitions have equal weights at $\xi=0$, corresponding to $\alpha=B$. Applying \cref{eq:alpha-def}, the crossover time when two transitions are equal is
\begin{align}
 t_*&=\frac{B-2\varepsilon}{2\delta}.
 \label{eq:binary-crossover-time}
\end{align}
This crossover occurs at a positive time when $B>2\epsilon$. If this condition is violated, then the transition from the primary state to the vacuum state will become dominant from the start, and there will be no other successive dominant transitions at intermediate time. The conditional output and input energies are
\begin{align}
 E_{\rm out}
 &=E_{\cO}p_{\cO},
 &
 E_{\rm in}
 &=E_{\cO}p_0.
 \label{eq:binary-energies}
\end{align}

The sum of the input and output energies remains fixed at $E_{\cO}$. The global von Neumann entropy of the resulting two-state mixture is given by
\begin{align}
 S_{\rm global}(\xi)
 &=\log\!\left(2\cosh\frac{\xi}{2}\right)
 -\frac{\xi}{2}\tanh\frac{\xi}{2},
 \label{eq:binary-entropy}
\end{align}
which reaches its maximum value $\log2$ at $\xi=0$. Thus, this two-transition model provides a particularly clear example of how the mean output energy decreases monotonically while the global entropy exhibits a maximum during the evolution. The detailed calculations are mentioned in 
\cref{{app:2channels}}. These expressions are exact only within the two-transition model. Their applicability to a general local operator depends on whether all other transitions can be neglected.

The logistic behavior derived above is also not restricted to the vacuum-primary pair. More generally, whenever two transitions dominate over all others, their normalized weights take the same logistic form. Consider two allowed transitions $i=(n_i,m_i)$ and $j=(n_j,m_j)$ with unnormalized weights $W_i$ and $W_j$. If the contributions of other transitions are negligible, the normalized weights take the following form:
\begin{align}
 p_i
 &=\frac{1}{1+W_j/W_i},
 \nonumber\\
 \log\frac{W_j}{W_i}
 &=
 -\alpha(E_{n_j}-E_{n_i})
 -B(E_{m_j}-E_{m_i})
 +\log\frac{\absq{\cO_{n_jm_j}}}{\absq{\cO_{n_im_i}}}.
 \label{eq:general-logistic}
\end{align}

This expression shows that the logistic structure is a general consequence of competition between two exponentially weighted transition channels. However, the existence of a logistic distribution does not uniquely determine the quantum state near the crossover. The transition weights specify the contributions associated with different transitions, but the density matrix also depends on the coherence between their outputs.

If the two transitions arise from orthogonal input states, tracing out the thermal purifier removes the coherence between their contributions. The resulting output is then a classical mixture and the entropy approaches $\log2$. If two transitions share the same input state, the corresponding output remains coherent, and the resulting state approaches a coherent superposition.

We now illustrate another limitation of the simple vacuum-primary picture through another example. The critical Ising CFT provides a particularly transparent counterexample to the crossover at $\alpha=B$~\cite{DiFrancesco1997}. Consider an initial mixture of the three primary states of the critical Ising CFT, with the local operator chosen as $\cO=\epsilon$. The corresponding scaling dimensions are
\begin{align}
 \Delta_\epsilon&=1,
 &
 \Delta_\sigma&=\frac18,
 &
 \Delta_{\one}&=0.
 \label{eq:Ising-dimensions-main}
\end{align}
The fusion rule $\sigma\times\epsilon=\sigma$ implies $\bra{\sigma}\epsilon\ket{\sigma}\neq0$. The spin primary $\ket{\sigma}$ thus provides an additional accessible output state that competes with both $\ket{\epsilon}$ and the vacuum.
To determine which transition dominates during the evolution, we denote $\omega=2\pi/L$, where $L$ is the circumference of the spatial circle, and the three leading exponents are
\begin{align}
 \epsilon:0\to\epsilon
 &\quad\longrightarrow\quad \alpha\omega,
 \nonumber\\
 \sigma:\sigma\to\sigma
 &\quad\longrightarrow\quad \frac{\alpha+B}{8}\omega,
 \nonumber\\
 0:\epsilon\to0
 &\quad\longrightarrow\quad B\omega.
 \label{eq:Ising-three-exponents}
\end{align}
Comparing these leading exponents in \cref{eq:Ising-three-exponents}, we obtain the following sequence of dominant output states as the Euclidean filtering parameter $\alpha$ increases, up to corrections from factors related to the transition:
\begin{align}
 \ket{\epsilon}
 &\quad\text{for}\quad \frac{\alpha}{B}<
 \frac{1}{7},
 \nonumber\\
 \ket{\sigma}
 &\quad\text{for}\quad \frac{1}{7}<\frac{\alpha}{B}<7,
 \nonumber\\
 \ket{0}
 &\quad\text{for}\quad \frac{\alpha}{B}>7.
 \label{eq:Ising-phase-sequence}
\end{align}
The self-dual point $\alpha=B$ lies deep inside the $\sigma$ regime, where the global output is dominated by the spin primary and approaches a pure state, rather than an equal mixture of the vacuum and $\ket{\epsilon}$. The detailed calculation and exact results are mentioned in \cref{app:ising}.  The Ising example therefore illustrates why the vacuum-primary description cannot be regarded as universal. The appropriate principle is, instead, the lower transition hull, which incorporates the full set of accessible transitions. It determines not only the possible dominant output states but also the sequence in which they become dominant during complex time evolution.

\subsection{Thermofield Purification}
In this section, we investigate the complex time evolution from a complementary perspective, that is, to start from purifying the initial Gibbs state. In the purification picture, the thermal mixed state is represented as the reduced state of a pure state in an enlarged Hilbert space. To this end, we introduce an auxiliary copy of the Hilbert space denoted by $R$, and the original system is labeled by $L$. The thermofield double (TFD) state is defined as ~\cite{Maldacena2003}
\begin{align}
 \ket{\mathrm{TFD}_B}
 &=\frac{1}{\sqrt{Z(B)}}
 \sum_m\ee^{-\frac{B}{2}E_m}
 \ket{m}_L\ket{m^*}_R,
 \label{eq:TFD}
\end{align}
where the star denotes the conventional anti-unitary conjugation on the right copy. Tracing over $R$ reproduces the original Gibbs ensemble on $L$.

Now, we apply $\cO$ and the complex-time filter only on the left, which gives the following normalized pure state
\begin{align}
 \ket{\Phi_{B,\alpha}(t)}
 &=\frac{1}{\sqrt{\cQ(B,\alpha)}}
 \sum_{n,m}
 \ee^{-\frac{\alpha}{2}E_n}
 \ee^{-\frac{B}{2}E_m}
 \ee^{-\ii tE_n}
 \cO_{nm}
 \ket{n}_L\ket{m^*}_R.
 \label{eq:purified-state}
\end{align}
Tracing the right copy gives \cref{eq:master-density}.  The matrix $X_{B,\alpha}$ in \cref{eq:X-factorization} is precisely the coefficient matrix of this bipartite state, so its singular values are the Schmidt coefficients before normalization.  

At large $\alpha$, the left output is forced into the vacuum and the purified state factorizes as
\begin{align}
 \ket{\Phi_{B,\alpha}}
 &\underset{\alpha\to\infty}{\longrightarrow}
 \ket{0}_L\otimes\ket{\chi_B}_R,
 \label{eq:late-TFD-factorization}
 \\
 \ket{\chi_B}_R
 &=\frac{
 \sum_m\ee^{-\frac{B}{2}E_m}
 \cO_{0m}\ket{m^*}_R
 }{\sqrt{A_{00}(B)}}.
 \label{eq:chiB}
\end{align}
The right state is a Euclidean-filtered superposition of every input state that $\cO$ maps to the vacuum.  It becomes the conjugate primary only in the low-temperature regime, where this primary is the unique lowest-energy state and is accessible by $\cO$. Thus, filtering the left copy into the vacuum does not, in general, select a unique excitation on the right. It retains the contributions of all compatible input states.

In the previous two-transition model, \cref{eq:purified-state} reduces to
\begin{align}
 \ket{\Phi(t)}
 &=
 \sqrt{p_{\cO}}\,
 \ee^{-\ii tE_{\cO}}
 \ket{\cO}_L\ket{0}_R
 +\ee^{\ii\varphi}\sqrt{p_0}\,
 \ket{0}_L\ket{\cO^*}_R.
 \label{eq:binary-TFD}
\end{align}
Here $p_0+p_{\mathcal O}=1$, and $\varphi$ is the relative phase. For $\alpha<B$, the first term dominates and the excitation is primarily on the left; for $\alpha>B$, the second term dominates and it is primarily on the right. At $\alpha=B$, the two weights are equal, $p_0=p_{\mathcal O}=1/2$, and the state carries one ebit of entanglement. Since the full purified state is pure, the entropy of either copy equals the entropy of the mixed output state, giving
\begin{align}
 S_{L:R}&=S_{\rm global},
 &
 I(L:R)&=2S_{\rm global},
 \label{eq:TFD-mutual-info}
\end{align}
and the entanglement negativity is expressed as
\begin{align}
 \mathcal N_{L:R}
 &=\sqrt{p_0p_{\cO}}
 =\frac{1}{2\cosh(\xi/2)}.
 \label{eq:binary-negativity}
\end{align}
On the other hand, for the Ising CFT example mentioned in the last section, \cref{eq:purified-state} reduces to
\begin{align}
    \ket{\Phi(t)} = 
 e^{-it\omega}\sqrt{p_{\epsilon}} \ket{\epsilon}_L\ket{0^*}_R + 
 e^{-it\omega/8}\sqrt{p_{\sigma}}
 \ket{\sigma}_L\ket{\sigma^*}_R + 
 e^{i\varphi}\sqrt{p_{0}}
 \ket{0}_L\ket{\epsilon^*}_R.
 \label{eq:normalised-TFD-ising}
\end{align}
In this case, the dominant purified state at the self-dual point $\alpha=B$ is $\ket{\sigma}_L\ket{\sigma^*}_R$, which is a product state across the two copies. Self-duality therefore does not by itself imply maximal entanglement. Instead, distinct enhancements of entanglement appear near the $\epsilon\leftrightarrow\sigma$ and $\sigma\leftrightarrow0$ transitions, where different transitions compete.

More generally, each dominant point $(E_n,E_m - \frac{\log\absq{\cO_{nm}}}{B})$ on the transition hull corresponds at leading order to a product vector $\ket{n}_L\ket{m^*}_R$.  At an edge of the hull two or more such vectors compete.  If their left and right labels are both distinct, the Schmidt spectrum acquires several nonzero entries and the global mixed-state entropy rises.  If one label is shared, the dominant sum remains rank one.  In this way the thermofield purification turns the convex-hull phase diagram into a network of conditional transfers between the two copies, while preserving enough information to distinguish classical mixing from coherent interference.

\subsection{Interval Entropy Estimation for Compact Space}
In this section, we begin our analysis of interval entropy by examining the stress tensor, whose expectation value in the primary states determines the change in the vacuum modular Hamiltonian. This provides a useful starting point for estimating the interval entropy. On a spatial circle, a primary state has a spatially uniform stress tensor.  For a primary state labeled $a$, with conformal weights $(h_a,\bar h_a)$, the Ward identity determines the expectation value
\begin{align}
 \braket{T}_a
 &=-\frac{\pi^2c}{6L^2}
 +\frac{4\pi^2h_a}{L^2},
 &
 \braket{\bar T}_a
 &=-\frac{\pi^2c}{6L^2}
 +\frac{4\pi^2\bar h_a}{L^2}.
 \label{eq:primary-stress-circle}
\end{align}
Here we have restored the Casimir contribution to the stress tensor, while retaining the shifted Hamiltonian convention used in previous sections.

If the asymptotic state is a classical mixture of orthogonal primary states with probabilities $p_a$, the stress tensor is simply the probability-weighted average of the individual contributions. In the previous two-transition model, only the vacuum and the primary state $\cO$ have contributions. Therefore, we obtain the following result
\begin{align}
 \braket{T}
 &=-\frac{\pi^2c}{6L^2}
 +p_{\cO}\frac{4\pi^2h_{\cO}}{L^2},
 \nonumber\\
 \braket{\bar T}
 &=-\frac{\pi^2c}{6L^2}
 +p_{\cO}\frac{4\pi^2\bar h_{\cO}}{L^2}.
 \label{eq:binary-stress-circle}
\end{align}

The dependence on $p_{\cO}$ makes the changes of different transitions during evolution particularly transparent. As the relative weights of the dominant channels change, the stress tensor interpolates between their corresponding expectation values. In particular, if an additional primary channel becomes dominant, an intermediate plateau emerges.

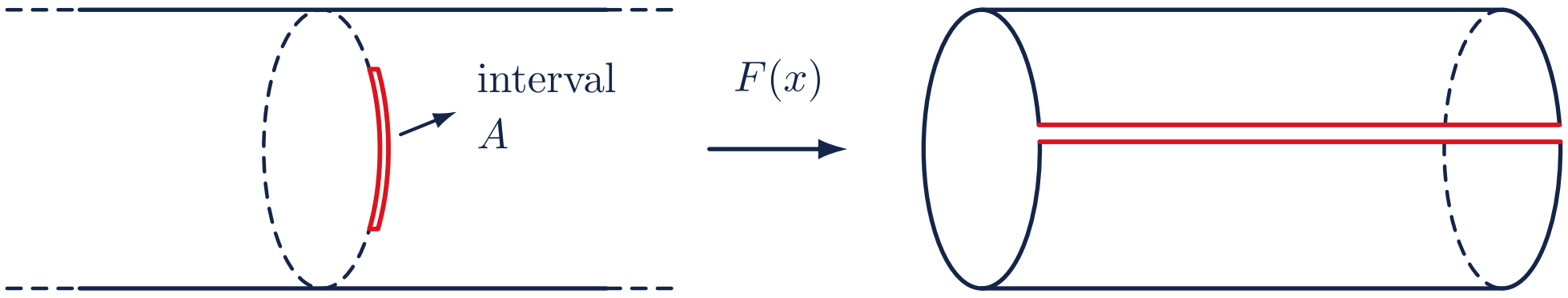
\begin{figure}[htbp]
\vspace{4mm}
\centering
\begin{tikzpicture}[
  line cap=round,
  line join=round,
  font=\small,
  outline/.style={draw=ink,line width=1pt},
  support/.style={draw=supportred,line width=1.1pt},
  hidden/.style={draw=ink,line width=.85pt,dash pattern=on 3.3pt off 2.7pt},
  axis/.style={draw=ink,line width=1pt,-{Latex[length=2.5mm,width=1.7mm]}},
  callout/.style={draw=ink,line width=.8pt,-{Latex[length=2mm,width=1.35mm]}},
  annotation/.style={align=left,inner sep=1.5pt,text=ink}
]

\draw[hidden] (-.60,1.15)--(0,1.15);
\draw[hidden] (-.60,-1.15)--(0,-1.15);

\draw[outline] (0,1.15)--(4.35,1.15);
\draw[outline] (0,-1.15)--(4.35,-1.15);

\draw[hidden] (4.35,1.15)--(4.95,1.15);
\draw[hidden] (4.35,-1.15)--(4.95,-1.15);

\draw[hidden]
  (2.00,0) ellipse [x radius=.48,y radius=1.15];

\draw[support]
  ({2+.48*cos(35)},{1.15*sin(35)})
  arc[
    start angle=35,end angle=-35,
    x radius=.48,y radius=1.15
  ]
  -- ({2.07+.48*cos(35)},{-1.15*sin(35)})
  arc[
    start angle=-35,end angle=35,
    x radius=.48,y radius=1.15
  ]
  -- cycle;
\draw[callout] (2.65,.12)--(3.12,.31);
\node[annotation,anchor=west] at (3.22,.36)
  {interval\\$A$};
\draw[axis] (5.20,0)--(6.35,0)
  node[midway,above=7pt,text=ink] {$F(x)$};
\draw[outline] (7.45,1.15)--(11.75,1.15);
\draw[outline] (7.45,-1.15)--(11.75,-1.15);
\draw[outline] (7.45,1.15)
  arc[
    start angle=90,end angle=270,
    x radius=.48,y radius=1.15
  ];
\draw[outline] (7.45,1.15)
  arc[
    start angle=90,end angle=10,
    x radius=.48,y radius=1.15
  ];
\draw[outline] (7.9293,.0602)
  arc[
    start angle=3,end angle=-90,
    x radius=.48,y radius=1.15
  ];
\draw[hidden] (11.75,1.15)
  arc[
    start angle=90,end angle=270,
    x radius=.48,y radius=1.15
  ];
\draw[outline] (11.75,1.15)
  arc[
    start angle=90,end angle=10,
    x radius=.48,y radius=1.15
  ];
\draw[outline] (12.2293,.0602)
  arc[
    start angle=3,end angle=-90,
    x radius=.48,y radius=1.15
  ];
\path[fill=white]
  (7.932,.068) rectangle (12.23,.192);
\draw[support] (7.9227,.1997)--(12.2227,.1997);
\draw[support] (7.9293,.0602)--(12.2293,.0602);
\end{tikzpicture}
\caption{Conformal map from a cylinder with a cut to an annulus.}
\label{fig:2}
\end{figure}

The interval entropy requires more care than the stress tensor, and to make progress, we consider the vacuum modular Hamiltonian, which provides a useful reference for estimating the excess entropy. Consider a spatial interval $A=[-\ell/2,\ell/2]$ on the circle. Let $\rho_A$ denote the reduced density matrix of the state under consideration, and let $\rho_{A,0}$ denote the corresponding reduced density matrix of the vacuum. Their modular Hamiltonians are defined by
\begin{align}
    K_A&=-\log\rho_{A},
    &
    K_A^{(0)}&=-\log\rho_{A,0}.
\end{align}
Although the modular Hamiltonian of a general excited state is typically difficult to determine, conformal symmetry fixes the vacuum modular Hamiltonian of a single interval. In particular, it admits the local representation~\cite{Casini2011}
\begin{align}
 K_A^{(0)}
 &=2\pi\int_{-\ell/2}^{\ell/2}\dd x\,
 \frac{T_{00}(x)}{F'(x)}+\text{constant},
 \label{eq:modular-H}
\end{align}
where $T_{00} = (T + \bar{T})/2\pi$ and $F(x)$ is the conformal map that transforms the original geometry, a cylinder with a cut along the interval $A$, into an annulus, as illustrated in Figure~\ref{fig:2}. Therefore, for a circle of circumference $L$, this conformal transformation is written as

\begin{align}
    F(x) = \log \frac{\sin(\frac{\pi}{L}(x+\frac{\ell}{2}))}{\sin(\frac{\pi}{L}(\frac{\ell}{2}-x))}.
\end{align}
The derivative of this map determines the spatial weight with which the energy density enters the vacuum modular Hamiltonian. Defining $f_\ell(x)=1/F'(x)$, we find
\begin{align}
 f_{\ell}(x) &= \frac{1}{F'(x)}
 =\frac{L}{\pi}
 \frac{
 \sin\!\left[\frac{\pi}{L}(\frac{\ell}{2}-x)\right]
 \sin\!\left[\frac{\pi}{L}(\frac{\ell}{2}+x)\right]
 }{
 \sin(\pi\ell/L)
 },
 \label{eq:circle-modular-kernel}
\\
 K_A^{(0)}
 &=2\pi\int_{-\ell/2}^{\ell/2}\dd x\,
 f_{\ell}(x)T_{00}(x)+\text{constant}.
 \label{eq:circle-modular-H}
\end{align}

This expression connects the stress tensor and the interval entropy. Since the primary states considered above have spatially uniform energy densities, their contributions to the vacuum modular Hamiltonian are evaluated explicitly. The resulting change in modular energy allows us to estimate the interval entropy.

We again consider the previous two-transition model, where the system is a mixture of the vacuum and a single primary state labeled $\cO$. In this model, the excess energy density relative to the vacuum is spatially uniform as mentioned above. Using \cref{eq:binary-stress-circle}, we obtain the excess energy density above the vacuum
\begin{align}
    \Delta e = \braket{T_{00}}_{\cO}-\braket{T_{00}}_{vac} = \frac{2\pi p_{\cO} \Delta_{\cO}}{L^2},
\end{align}
where $\Delta_{\cO}=h_{\cO}+\bar h_{\cO}$ is the scaling dimension. Since the excess energy density is constant, the change in the expectation of the vacuum modular Hamiltonian is evaluated directly using \cref{eq:circle-modular-H}. Substituting $f_{\ell}(x)$ we find
\begin{align}
 \Delta\braket{K_A^{(0)}}
 &= 2\pi\Delta e \int_{-\ell/2}^{\ell/2}\dd x\,
 f_{\ell}(x)
 \nonumber\\
 &=2\pi \frac{2\pi p_{\cO} \Delta_{\cO}}{L^2} \frac{L^2}{2\pi^2} \left[
 1-\frac{\pi\ell}{L}
 \cot\!\left(\frac{\pi\ell}{L}\right)
 \right]
 \nonumber\\
 &=2p_{\cO}\Delta_{\cO}
 \left[
 1-\frac{\pi\ell}{L}
 \cot\!\left(\frac{\pi\ell}{L}\right)
 \right].
 \label{eq:modular-energy-circle}
\end{align}
It is important to distinguish the change in the modular Hamiltonian from the actual change in interval entropy. To make this precise, recall that the excess entropy relative to the vacuum is defined as
\begin{align}
    \Delta S_A &= S(\rho_A) - S(\rho_{A,0})
    \nonumber\\
    &= \Tr(\rho_A K_A) - \Tr(\rho_{A,0} K_A^{(0)}).
    \label{eq:excess-entropy}
\end{align}
On the other hand, the change in the expectation value of the vacuum modular Hamiltonian is
\begin{align}
    \Delta\braket{K_A^{(0)}} = \Tr(\rho_A K_A^{(0)}) - \Tr(\rho_{A,0}K_A^{(0)}).
\end{align}
This difference is exactly defined by the relative entropy between $\rho_A$ and the vacuum reduced density matrix $\rho_{A,0}$
\begin{align}
    S(\rho_A\Vert\rho_{A,0}) &= \Tr(\rho_A(\log \rho_A - \log \rho_{A,0}))
    \nonumber\\
    &=-\Tr(\rho_A K_A) + \Tr(\rho_A K_A^{(0)}).
    \label{eq:relative-entropy}
\end{align}
Hence, combining \cref{eq:excess-entropy} and \cref{eq:relative-entropy} gives the exact identity
\begin{align}
 S(\rho_A\Vert\rho_{A,0})
 &=\Delta\braket{K_A^{(0)}}-\Delta S_A.
 \label{eq:relative-entropy-identity}
\end{align}
The significance of this identity is twofold. First, since relative entropy is non-negative, the change in vacuum modular energy provides an upper bound on the excess entanglement entropy. Second, it identifies precisely the correction that must be included beyond the first-law approximation. In particular, substituting Eq.~\eqref{eq:modular-energy-circle} gives
\begin{align}
 \Delta S_A
 &=2p_{\cO}\Delta_{\cO}
 \left[
 1-\frac{\pi\ell}{L}
 \cot\!\left(\frac{\pi\ell}{L}\right)
 \right]
 -S(\rho_A\Vert\rho_{A,0}).
 \label{eq:entropy-relative-corrected}
\end{align}
This expression separates the interval entropy into two contributions: a modular-energy term determined entirely by the stress tensor, and a relative-entropy term encoding the remaining difference between the excited and vacuum reduced states. The former is evaluated from the one-point functions obtained above, while the latter generally requires additional information about the state.

To examine the short-interval behavior, we expand the modular-energy term in powers of $\ell/L$. Using the expansion $1-x\cot x=\frac{x^2}{3}+O(x^4)$, we obtain the leading stress tensor contribution to the excess entropy
\begin{align}
 \Delta S_A
 &=\frac{2\pi^2}{3}p_{\cO}\Delta_{\cO}
 \left(\frac{\ell}{L}\right)^2+\cdots,
 \label{eq:small-interval-leading}
\end{align}
provided that no lighter operator appearing in the relevant operator product expansion (OPE) generates a contribution to the relative entropy at a lower order. This qualification is important because, in a generic CFT, the leading short-interval behavior need not be determined solely by the stress tensor.

To illustrate the role of relative entropy more explicitly, consider a spinless heavy primary state $\mathcal O$. Within the identity-block approximation, the excess interval entropy on the branch continuously connected to the short-interval limit takes the form~\cite{Asplund2015,Bai2026}
\begin{align}
 \Delta S_{\cO}
 &=\frac{c}{3}
 \log\!\left[
 \frac{\sinh(\gamma a)}{\gamma\sin a}
 \right],
 &
 \gamma^2&=\frac{24h_{\cO}}{c}-1,
 &
 a&=\frac{\pi\ell}{L}.
 \label{eq:heavy-primary-entropy-difference}
\end{align}
This expression provides a useful example in which the interval entropy is compared directly with the modular-energy result. In particular, expanding the entropy at small $a$, we obtain
\begin{align}
 \Delta S_{\cO}
 &=\frac{4h_{\cO}}{3}a^2
 +\left(
 \frac{4h_{\cO}}{45}
 -\frac{16h_{\cO}^{2}}{15c}
 \right)a^4
 +\order(a^6).
 \label{eq:heavy-entropy-expansion}
\end{align}
The leading $a^2$ term agrees with the change in vacuum modular Hamiltonian derived earlier. This agreement is expected from the entanglement first law, which relates the leading variation of
entropy to the variation of modular energy. However, the agreement does not persist at the next order. Expanding the modular Hamiltonian expression gives
\begin{equation*}
\Delta\langle K_A^{(0)}\rangle
=\frac{4h_{\mathcal O}}{3}a^2
+\frac{4h_{\mathcal O}}{45}a^4
+O(a^6).
\end{equation*}
Comparing the two expansions, we see that the entropy contains an additional negative contribution at order $a^4$. According to \cref{eq:relative-entropy-identity}, this difference is precisely accounted for by the relative entropy:
\begin{align}
 S(\rho_{\cO,A}\Vert\rho_{0,A})
 &=\frac{16h_{\cO}^{2}}{15c}a^4+\order(a^6).
 \label{eq:heavy-relative-entropy}
\end{align}
This comparison demonstrates why the first-law approximation must be used with care. Although the vacuum modular Hamiltonian correctly captures the leading stress-tensor contribution to the
interval entropy, its higher-order expansion does not, by itself, give the corresponding higher-order entropy coefficients. Beyond leading order, the relative entropy must also be taken
into account. Related discussions of short-interval expansions and relative entropy are mentioned in Refs.~\cite{Sarosi2017,He2017,Ruggiero2017}.

So far, the explicit comparison has focused on a single primary state. We now return to the more general situation encountered in the Gibbs ensemble, where several primary states may contribute simultaneously. When the global state is a classical mixture of orthogonal primary states, the reduced density matrix of the interval takes the form
\begin{align}
 \rho_A&=\sum_a p_a\rho_A^{(a)},
 \label{eq:reduced-mixture}
\end{align}
where $p_a$ denotes the probability of state $a$, and $\rho_A^{(a)}$ is the corresponding reduced density matrix. Unlike the stress tensor expectation value, the entanglement entropy is not linear in the density matrix. Therefore, the entropy of the mixture is not generally equal to the probability-weighted average of the individual entropies. Nevertheless, its possible deviation from that average is constrained by the concavity of von Neumann entropy and the Holevo bound:
\begin{align}
 \sum_a p_aS(\rho_A^{(a)})
 &\leq S(\rho_A)
 \leq\sum_a p_aS(\rho_A^{(a)})+H(\{p_a\}),
 \label{eq:Holevo-bounds}
\end{align}
where $H(\{p_a\})=-\sum_a p_a\log p_a$ is the Shannon entropy associated with the distribution of the competing channels.

These bounds provide a useful simplification in the large $c$ regime. If only finitely many semiclassical branches contribute, the entropy of each branch scales as $O(c)$, while the additional mixing contribution is at most $O(1)$. Consequently, the leading large-$c$ interval entropy is determined by the probability-weighted average of the entropies of the individual branches.

This conclusion, however, depends on the number of competing channels. If the number of appreciably populated channels grows exponentially with $c$, the Shannon entropy itself becomes $O(c)$ and contributes at leading order. Thus, the probability-weighted approximation is reliable when the number of relevant semiclassical branches remains sufficiently small, but it need not hold when an exponentially large family of channels participates in the mixture. The large-$c$ regime is discussed further in \cref{app:largec}.

\section{Complex-Time Evolution on an Infinite Line}
\label{3:Infinite-evolution}
Having examined the finite-size system, we now turn to the complex time evolution of the Gibbs ensemble on an infinite spatial line. The absence of a finite spatial circumference allows us to obtain explicit expressions for the thermal correlation functions and to investigate how the local excitation evolves under the complex time filter.

The infinite-line theory can also be obtained as the leading high-temperature regime of a spatial circle, where $L\gg\Theta$ and $\Theta=B+\alpha$ is the effective inverse temperature introduced by the filtering protocol. In this limit, the global Gibbs trace is formally extensive, and the thermal partition function is not finite in the thermodynamic limit. We therefore interpret the relevant quantities either as local thermal correlation functions defined in a KMS state or as the thermodynamic limits of normalized finite-$L$ expressions.

This viewpoint is useful because the normalization of the filtered state is related directly to a thermal two-point function. For a primary operator $\cO$ with conformal weights $(h,\bar h)$ and total scaling dimension $\Delta=h+\bar h$, consider the normalized thermal two-point function at zero spatial separation:
\begin{align}
 G_{\Theta}(B) &= \frac{\Tr(e^{-\Theta H}\cO(B)\cO^\dagger(0))}{\Tr(e^{-\Theta H})}
 \nonumber\\
 &= \braket{\cO(B)\cO^\dagger(0)} \nonumber\\
 &=\left[
 \frac{\pi/\Theta}{\sin(\pi B/\Theta)}
 \right]^{2\Delta}.
 \label{eq:thermal-two-point}
\end{align}
The thermal two-point function obtained above allows us to determine the normalization of the filtered state without explicitly summing over individual energy eigenstates. The normalization factor and the thermal correlation function are related by
\begin{align}
 \cQ(B,\alpha)
 &=Z(\Theta)G_{\Theta}(B),
 &
 \Theta&=B+\alpha.
 \label{eq:line-Q}
\end{align}
From this relation, the energy contributions associated with the local insertion can be extracted directly from derivatives of $\log G_{\Theta}(B)$. The two filtering parameters, $B$ and $\alpha$, control the Euclidean evolution on opposite sides of the operator insertion. Differentiating with respect to either parameter therefore provides information about the corresponding input or output energy.

To simplify the resulting expressions, we introduce the dimensionless variable
\begin{align}
 u&=\frac{\pi B}{\Theta}.
 \label{eq:u-def}
\end{align}
In terms of $u$, differentiating the thermal two-point function with respect to $\alpha$ and $B$ gives the local-insertion contribution to the output and input energies respectively:
\begin{align}
 E_{\rm loc}^{\rm out}
 &=-\partial_\alpha\log G_{\Theta}(B)
 =\frac{2\Delta}{\Theta}
 \left(1-u\cot u\right),
 \label{eq:line-output-energy}
 \\
 E_{\rm loc}^{\rm in}
 &=-\partial_B\log G_{\Theta}(B)
 =\frac{2\Delta}{\Theta}
 \left[1+(\pi-u)\cot u\right].
 \label{eq:line-input-energy}
\end{align}
Comparing these two energies, we obtain the difference as follows:
\begin{align}
 E_{\rm loc}^{\rm out}-E_{\rm loc}^{\rm in}
 &=-\frac{2\pi\Delta}{\Theta}\cot u.
 \label{eq:line-energy-transfer}
\end{align}

The sign of this difference is controlled entirely by the relative magnitudes of $B$ and $\alpha$. When $B>\alpha$, the output energy exceeds the input energy, whereas $B<\alpha$ gives the opposite ordering. At $B=\alpha$, we have $u = \pi/2$ and the difference vanishes. Both energies in this case have the same value:
\begin{align}
 E_{\rm loc}^{\rm out}
 =E_{\rm loc}^{\rm in}
 =\frac{\Delta}{B}.
 \label{eq:selfdual-line-energy}
\end{align}
The energy fluctuations also contain useful information about the filtering process. The local-insertion contribution to the output-energy variance follows from the second derivative of the logarithm of the thermal correlation function:
\begin{align}
 \partial_\alpha^2\log G
 &=\frac{2\Delta}{\Theta^2}
 \left[
 1-2u\cot u+u^2\csc^2u
 \right].
 \label{eq:line-energy-variance}
\end{align}
To make the relation between energy imbalance and fluctuations more transparent, we now keep the total Euclidean evolution length $\Theta$ fixed and introduce $y=\alpha-B$. The mean energy difference and its variance are given by
\begin{align}
 \braket{\Delta E}
 &=-\frac{2\pi\Delta}{\Theta}
 \tan\!\left(\frac{\pi y}{2\Theta}\right),
 \nonumber\\
 \Var(\Delta E)
 &=\frac{2\pi^2\Delta}{\Theta^2}
 \sec^2\!\left(\frac{\pi y}{2\Theta}\right).
 \label{eq:line-transfer-statistics}
\end{align}
These expressions make the fluctuation-response structure explicit. In particular, the mean energy difference vanishes at the self-dual point, while its variance remains finite. The symmetry of the mean energy difference under $y\to-y$ also reflects the interchange of the input and output filtering intervals.

\subsection{Energy Density Evolution}
In this section, we investigate how the local excitation is distributed in space and how this distribution evolves in real time. While the previous results characterize the total energy associated with the operator insertion, the local stress tensor provides a more detailed description of the propagation and spreading of the excitation. Our main goal is to obtain the real time energy density profile at finite effective temperature and to compare its behavior with the corresponding zero-temperature local quench. In particular, we investigate how the thermal scale modifies the shape of the propagating energy pulses and their late-time behavior.

The stress tensor can be derived from the conformal Ward identity on the thermal cylinder. We introduce the Euclidean coordinate $w=\tau+iX$ with $\tau\sim\tau+\Theta$, where $X$ denotes the spatial coordinate and $\Theta$ is the circumference of the Euclidean-time circle. Then we place the two operator insertions at $w_2=ix_0$ and $w_1=B+ix_0$, so that they are separated by a Euclidean time interval $B$ at the same spatial position $x_0$. The real-time energy-density profile is then obtained by analytical continuation from Euclidean to Lorentzian time.

To carry out this calculation, we first recall the conformal Ward identity on the complex plane. For a primary operator $\cO$ of holomorphic conformal weight $h$, the normalized three-point function involving the stress tensor is
\begin{align}
 \frac{
 \braket{T(z)\cO(z_1)\cO^\dagger(z_2)}
 }{
 \braket{\cO(z_1)\cO^\dagger(z_2)}
 }
 &=h\frac{z_{12}^{2}}
 {(z-z_1)^2(z-z_2)^2},
 \label{eq:app-plane-Ward}
\end{align}
where $z_{12}=z_1 - z_2$. To apply it to the thermal system, we map the thermal cylinder $w=\tau+\ii X$, with $\tau\sim\tau+\Theta$, to the complex plane by
\begin{align}
 z&=\exp\!\left(\frac{2\pi\ii w}{\Theta}\right).
 \label{eq:app-cylinder-map}
\end{align}
Under this conformal transformation, the stress tensor transforms according to 
\begin{align}
 T(w)
 &=\left(\frac{\dd z}{\dd w}\right)^2T(z)
 +\frac{c}{12}\{z,w\},
 &
 \{z,w\}&=\frac{2\pi^2}{\Theta^2},
 \label{eq:app-T-transform}
\end{align}
where $\{z,w\}$ denotes the Schwarzian derivative. The two terms have distinct physical meaning: the first describes the contribution from the primary insertions, while the second accounts for the thermal background arising from the cylinder geometry.

Combining this transformation with \cref{eq:app-plane-Ward}, we obtain the normalized stress tensor expectation value on the thermal cylinder:
\begin{align}
 \frac{
 \braket{T(w)\cO(w_1)\cO^\dagger(w_2)}_{\Theta}
 }{
 \braket{\cO(w_1)\cO^\dagger(w_2)}_{\Theta}
 }
 &=\frac{\pi^2c}{6\Theta^2}
 +\frac{\pi^2h}{\Theta^2}
 \frac{
 \sin^2\!\left[\frac{\pi}{\Theta}(w_1-w_2)\right]
 }{
 \sin^2\!\left[\frac{\pi}{\Theta}(w-w_1)\right]
 \sin^2\!\left[\frac{\pi}{\Theta}(w-w_2)\right]
 }.
 \label{eq:app-cylinder-Ward}
\end{align}
To isolate the energy carried by local excitation, we subtract the thermal-background contribution, given by the first term in \cref{eq:app-cylinder-Ward}. Substituting $w_2=\ii x_0$ and $w_1=B+\ii x_0$, followed by analytic continuation to real time, we obtain the excess stress tensor components
\begin{align}
 \Delta T(X,t)
 &=\frac{\pi^2h}{\Theta^2}
 \frac{
 \sin^2(\pi\alpha/\Theta)
 }{
 \left[
 \sinh^2\!\left(\frac{\pi(t+X-x_0)}{\Theta}\right)
 +\sin^2\!\left(\frac{\pi\alpha}{2\Theta}\right)
 \right]^2
 },
 \label{eq:thermal-stress-holo}
 \\
 \Delta\bar T(X,t)
 &=\frac{\pi^2\bar h}{\Theta^2}
 \frac{
 \sin^2(\pi\alpha/\Theta)
 }{
 \left[
 \sinh^2\!\left(\frac{\pi(t-X+x_0)}{\Theta}\right)
 +\sin^2\!\left(\frac{\pi\alpha}{2\Theta}\right)
 \right]^2
 }.
 \label{eq:thermal-stress-antiholo}
\end{align}
These expressions describe two oppositely propagating energy-density profiles, centered at $X=x_0-t$ and $X=x_0+t$, respectively. Their spatial dependence is controlled by the hyperbolic functions, while the ratio $\alpha/\Theta$ determines the effect of the Euclidean filtering on their amplitudes and widths. 

An important consistency check is to verify that integrating these local profiles reproduces the output energy obtained earlier from the thermal two-point function. We begin by evaluating the spatial integral. To evaluate the spatial integral, we introduce the variables
\begin{align}
 a&=\frac{\pi\alpha}{2\Theta},
 &
 q&= \frac{\pi (t-X+x_0)}{\Theta}.
 \label{eq:app-aq}
\end{align}
The relevant integral then takes the form
\begin{align}
 J(a)
 &=\int_{-\infty}^{\infty}
 \frac{\dd q}{\sinh^2q+\sin^2a}.
 \label{eq:app-J-def}
\end{align}
With the substitution $z=\tanh q$, the infinite integration range is mapped to $z \in [-1,1]$, yielding
\begin{align}
 J(a)
 &=\int_{-1}^{1}
 \frac{\dd z}{\sin^2a+\cos^2a\,z^2}
 =\frac{\pi-2a}{\sin a\cos a}.
 \label{eq:app-J-result}
\end{align}
Taking the negative derivative of $J(a)$ with respect to $\sin^2a$, we obtain
\begin{align}
 K(a)
 &=\int_{-\infty}^{\infty}
 \frac{\dd q}{\left(\sinh^2q+\sin^2a\right)^2}
 \nonumber\\
 &=\frac{
 \sin2a+(\pi-2a)\cos2a
 }{
 2\sin^3a\cos^3a
 }.
 \label{eq:app-K-result}
\end{align}
Since $\sin^2(\pi\alpha/\Theta)=\sin^22a$, the result can be expressed as
\begin{align}
 \sin^22a\,K(a)
 &=4\left[1+(\pi-2a)\cot2a\right].
 \label{eq:app-integral-simplification}
\end{align}
Since $u=\pi B/\Theta=\pi-2a$ and $\cot2a=-\cot u$, the spatial integral of the holomorphic excess stress tensor becomes
\begin{align}
 \frac{1}{2\pi}\int\dd X\,\Delta T
 &=\frac{2h}{\Theta}(1-u\cot u).
 \label{eq:app-chiral-energy-integral}
\end{align}
The same calculation applies to the antiholomorphic component. With the convention $H=(2\pi)^{-1}\int\dd X(T+\bar T)$ and combining the two contributions, the result satisfies
\begin{align}
 \frac{1}{2\pi}\int_{-\infty}^{\infty}\dd X\,
 \bigl(\Delta T+\Delta\bar T\bigr)
 &=\frac{2\Delta}{\Theta}(1-u\cot u).
 \label{eq:stress-energy-check}
\end{align}
This agrees exactly with \cref{eq:line-output-energy}.
The agreement confirms that the energy obtained by differentiating the thermal two-point function is fully reproduced by integrating the local stress tensor profile. It also provides a consistency check on the
analytic continuation used to obtain the Lorentzian energy density.

Having established this connection, we now check several limiting cases to better understand the physical behavior of the energy density. These limits allow us to recover the familiar zero temperature protocol, identify the special behavior at the self-dual point, and determine how the excitation decays under stronger filtering.

\begin{figure}[htbp]
\centering

\begin{tikzpicture}
\begin{axis}[
    width=0.85\linewidth,
    height=7.5cm,
    xlabel={$t$},
    ylabel={$\Delta T(X,t)$},
    xmin=0,
    xmax=15,
    ymin=0,
    domain=0:15,
    samples=200,
    grid=none,
    legend style={
        at={(0.98,0.97)},
        anchor=north east,
        draw=none,
        fill=white,
        font=\small
    },
    legend entries={
        {$B=1$},
        {$B=5$},
        {$B=10$},
        {$B=50$},
        {Zero-temperature Limit}
    }
]

\addplot[blue!80!black,thick]
{
  eqThreeFourteen(
    x,\xzeroplot-x,\xzeroplot,1)
};

\addplot[teal!80!black,thick]
{
  eqThreeFourteen(
    x,\xzeroplot-x,\xzeroplot,5)
};

\addplot[orange!90!black,thick]
{
  eqThreeFourteen(
    x,\xzeroplot-x,\xzeroplot,10)
};

\addplot[red,very thick]
{
  eqThreeFourteen(
    x,\xzeroplot-x,\xzeroplot,50)
};

\addplot[
    black,
    thick,
    dash pattern=on 7pt off 7pt
]
{
  eqThreeTwentyThree(
    x,\xzeroplot-x,\xzeroplot)
};

\end{axis}
\end{tikzpicture}

\caption{
Zero-temperature limit of the excess stress tensor. As the inverse temperature $B$ increases, the finite temperature curves approach the vacuum result. The plotting parameters are $h=1$, $\varepsilon=0.8$, $\delta=0.10$, and $x_0=0$, with $X=x_0-t$.
}

\label{fig:exact-zero-temperature-limit}
\end{figure}
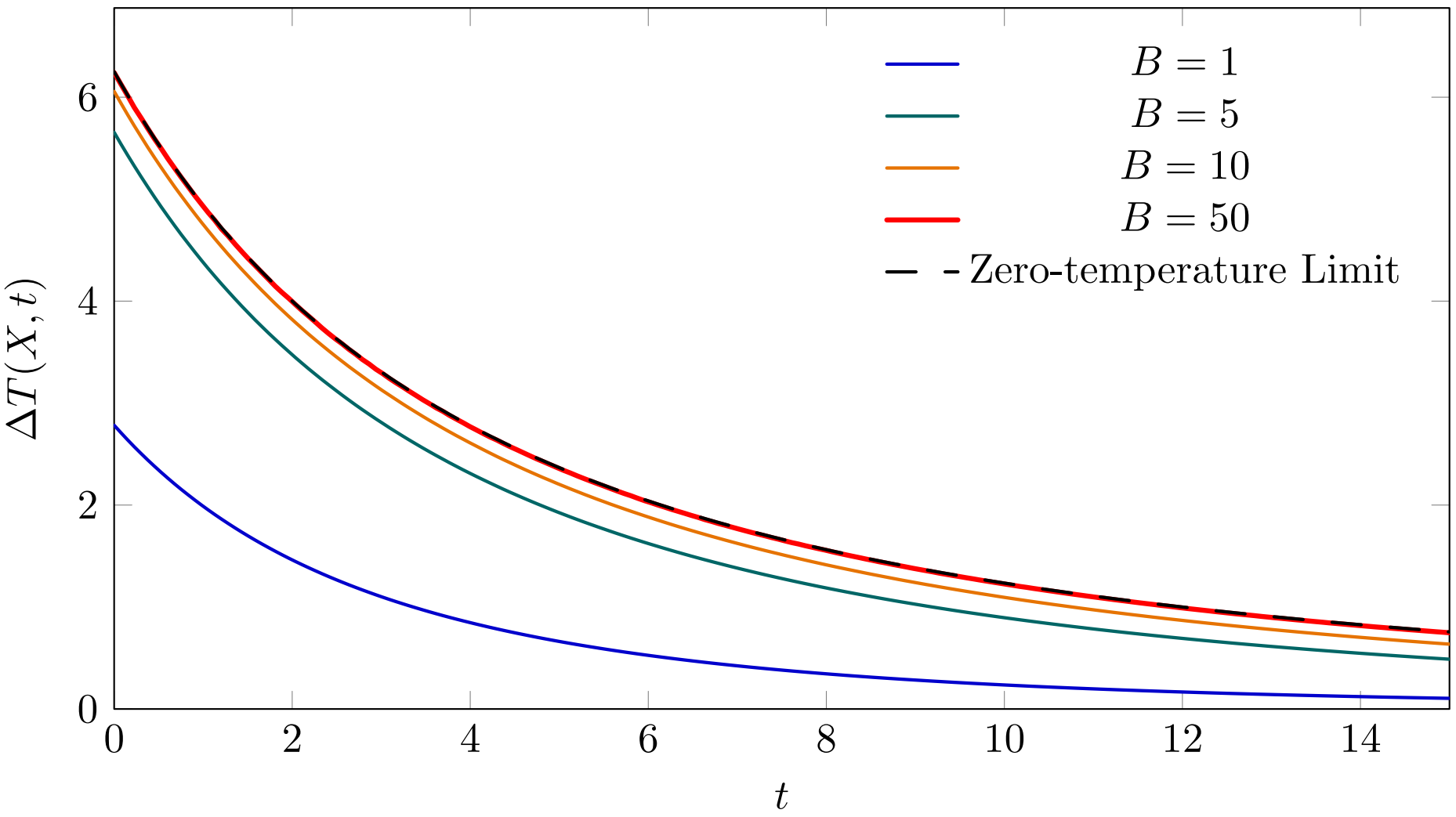

We first consider the zero-temperature limit. Taking $B\to\infty$ while keeping $\alpha=2s$ fixed, \cref{eq:thermal-stress-holo} reduces to 
\begin{align}
 \lim_{B \to \infty}\Delta T(X,t)
 &=
 \frac{4hs^2}{\left[(t+X-x_0)^2+s^2\right]^2}.
 \label{eq:vacuum-line-limit}
\end{align}
Together with the corresponding antiholomorphic contribution, this reproduces the energy-density profile of the vacuum complex-time local quench studied in Ref.~\cite{Bai2026}. As illustrated in Figure~\ref{fig:exact-zero-temperature-limit}, the finite-temperature stress tensor approaches the vacuum result as the inverse temperature $B$ increases.

This result shows that the thermal construction reduces to the vacuum protocol when the initial temperature approaches zero. However, at finite temperature, the additional
thermal scale modifies the profile and leads to different behavior with stronger filtering.

Before examining this, we consider the self-dual point $\alpha=B$, where the input and output energy contributions become equal. The stress tensor \cref{eq:thermal-stress-holo} is therefore
\begin{align}
 \Delta T_*(X,t)
 &=\frac{\pi^2h}{4B^2}
 \frac{1}{
 \left[
 \sinh^2\!\left(\frac{\pi(t+X-x_0)}{2B}\right)
 +\frac12
 \right]^2},
 \label{eq:selfdual-stress}
\end{align}
whose peak is $\pi^2h/B^2$ obtained at $X=x_0-t$. Thus, although the integrated input and output energies are balanced at the self-dual point, the excitation still remains, with a finite peak determined by the inverse temperature $B$.

\begin{figure}[htbp]
\centering

\begin{tikzpicture}
\begin{axis}[
    width=0.7\linewidth,
    height=7.5cm,
    xlabel={$t$},
    ylabel={$T(X,t)$},
    xmin=30,
    xmax=220,
    domain=30:220,
    samples=240,
    ymode=log,
    grid=none,
    legend style={
        at={(0.98,0.97)},
        anchor=north east,
        draw=none,
        fill=white,
        font=\small
    },
    legend entries={
        {Total stress tensor},
        {Excess stress tensor},
        {Thermal background}
    }
]

\addplot[
    black!75!black, very thick
]
{
  eqThreeFourteen(x,\xzeroplot-x,\xzeroplot,\Bplot)+
  eqThreeTwentyEight(x,\Bplot)
};

\addplot[
    red, very thick, dash pattern=on 6pt off 4pt
]
{
  eqThreeTwentyFive(x,\xzeroplot-x,\xzeroplot,\Bplot)
};

\addplot[
    blue, very thick, dash pattern=on 6pt off 4pt
]
{
  eqThreeTwentyEight(x,\Bplot)
};

\end{axis}
\end{tikzpicture}

\caption{
Late-time behavior of the stress tensor. The black solid line represents the total stress tensor, while the red and blue dashed lines correspond to the operator-induced excess stress tensor and the thermal background respectively. At late times, the operator induced contribution decays faster, and the total stress tensor gradually approaches the thermal background. The parameters are $B=1$, $h=1$, $c=1$, $\varepsilon=0.8$, $\delta=0.10$, and $x_0=0$,
with $X=x_0-t$.
}

\label{fig:late-time-comparison}
\end{figure}
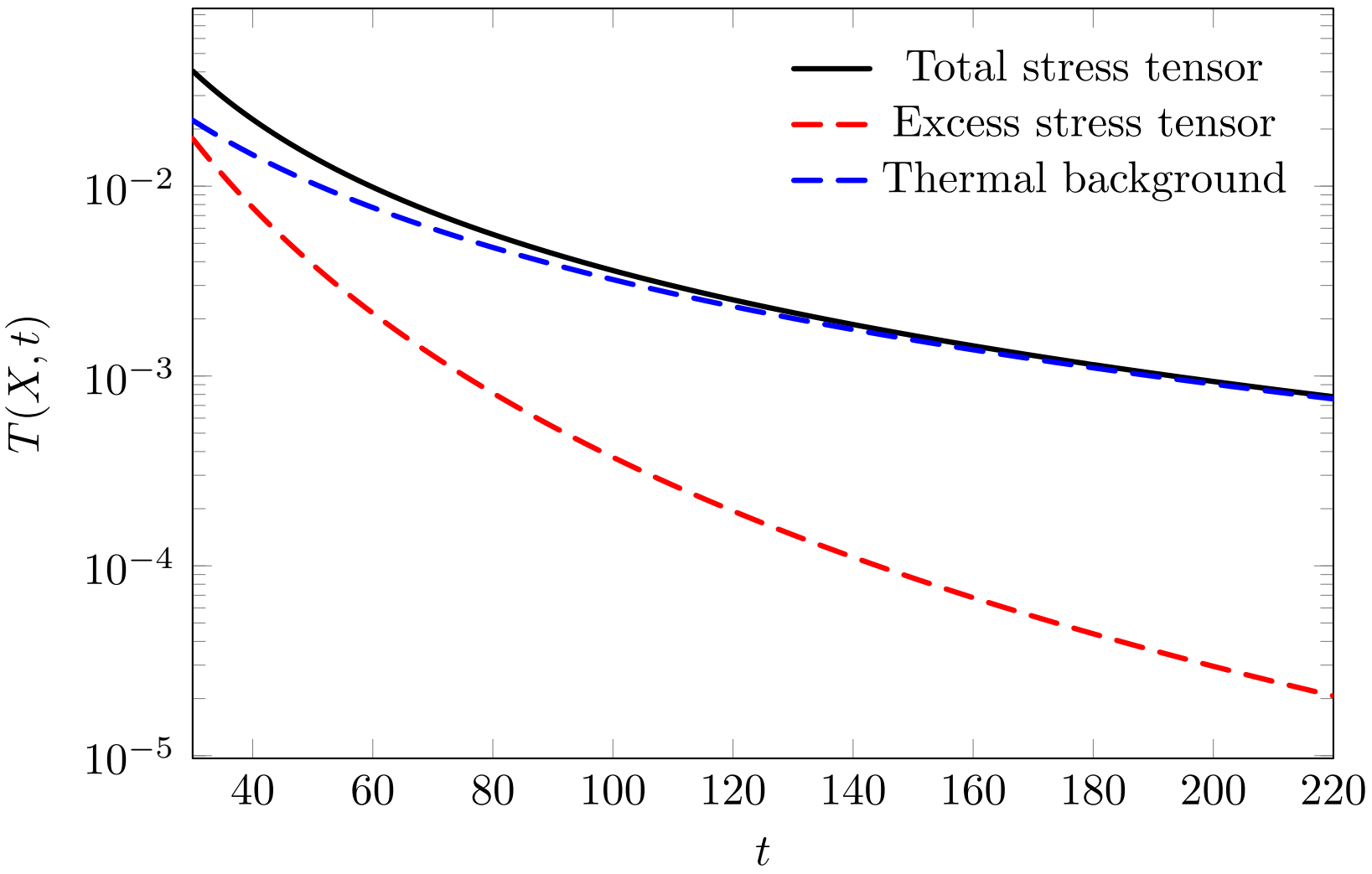

We now investigate the strong-filtering regime $\alpha\gg B$, with $B$ fixed. This limit reveals a qualitative difference between
the thermal protocol and the vacuum local quench. Since $\Theta=B+\alpha\simeq\alpha$, the holomorphic energy density becomes
\begin{align}
 \Delta T(X,t)
 &\simeq
 (\frac{\pi^2h}{\Theta^2}
\sin^2(\pi(1-\frac{B}{\Theta})) / (\sinh^2\frac{\pi y}{\Theta}
+1)^2
 \nonumber\\
 &\simeq
 \frac{\pi^4hB^2}{\Theta^4}
 \operatorname{sech}^4\!\left(
 \frac{\pi(t+X-x_0)}{\Theta}
 \right).
 \label{eq:late-line-stress}
\end{align}
The corresponding behavior of the integrated output energy follows directly from \cref{eq:line-output-energy}. In the same limit, $u=\pi B/\Theta\ll1$, and the expansion
\begin{align*}
u\cot u &=1-\frac{u^2}{3}-\frac{u^4}{45}+\cdots
\end{align*}
gives the estimation for the output energy:
\begin{align}
 E_{\rm loc}^{\rm out}
 &= \frac{2\Delta}{\Theta}(1-u\cot u) 
 \simeq
 \frac{2\pi^2\Delta B^2}{3\Theta^3}.
 \label{eq:late-line-energy}
\end{align}
Since we have $\alpha(t)\simeq2\delta t$ with $\delta>0$ at late times, we obtain 
\begin{align}
 \Delta T(X,t)&\sim t^{-4},
 &
 E_{\rm loc}^{\rm out}(t)&\sim t^{-3}.
 \label{eq:line-power-laws}
\end{align}
This result should be distinguished from the energy density that represents the thermal background. The latter is determined by the thermal cylinder geometry and has the expectation values
\begin{align}
 \braket{T}_{\rm th}
 &=\braket{\bar T}_{\rm th}
 =\frac{\pi^2c}{6\Theta^2}.
 \label{eq:thermal-background-stress}
\end{align}
Under the same late-time scaling $\Theta(t)\sim t$, the thermal contribution therefore decays as $t^{-2}$, more slowly than the $t^{-4}$ operator-dependent excess. As illustrated in Figure~\ref{fig:late-time-comparison}, the total stress tensor gradually approaches the thermal background at late times.

As a result, the full stress tensor exhibits two distinct late-time scales: an $O(t^{-2})$ contribution from the filtered thermal background and an $O(t^{-4})$ correction associated with the local operator insertion. The faster suppression of the latter is a characteristic feature of the thermal protocol. It reflects the
difference between the Gibbs ensemble and the vacuum.

\subsection{Interval Entropy Estimation for Infinite Space}
The last section shows that the late-time energy density separates into a slowly decaying thermal background and a more rapidly suppressed operator-dependent contribution. In this section, we investigate whether a similar separation appears in the entanglement entropy of a spatial interval. We start by discussing the thermal background. For a single interval $A$ of length $\ell$ on an infinite line, the entanglement entropy of a thermal state is~\cite{Calabrese2004}
\begin{align}
 S_A^{\rm th}(\Theta)
 &=\frac{c}{3}
 \log\!\left[
 \frac{\Theta}{\pi\epsilon_{\rm UV}}
 \sinh\!\left(\frac{\pi\ell}{\Theta}\right)
 \right],
 \label{eq:thermal-interval-entropy}
\end{align}
where $\epsilon_{\rm{UV}}$ is the ultraviolet cutoff. As $\Theta(t)$ increases, the thermal state approaches the vacuum. The approach to this limit can be made explicit by comparing the thermal interval entropy with its zero-temperature counterpart. To show this, we first recall that the entanglement entropy of a single interval of length $\ell$ in the zero-temperature vacuum is
\begin{align}
    S_A^{(0)}&=\frac c3\log\frac{\ell}{\epsilon_{\rm UV}}.
\end{align}
At late times, $\Theta$ becomes large, and the corresponding entropy difference can be expanded in powers of $\ell/\Theta$:
\begin{align}
 S_A^{\rm th}-S_A^{(0)}
 &=\frac c3
 \log\left[
 \frac{\Theta}{\pi\ell}
 \sinh\left(\frac{\pi\ell}{\Theta}\right)
 \right]
 \nonumber\\
 &=\frac{c\pi^2\ell^2}{18\Theta^2}
 -\frac{c\pi^4\ell^4}{540\Theta^4}
 +\order(\Theta^{-6}).
 \label{eq:thermal-entropy-expansion}
\end{align}
The leading correction is therefore proportional to $\Theta^{-2}$. Under the late time considered in the previous subsection, this corresponds to a $t^{-2}$ decay of the excess thermal entropy. This behavior is consistent with the decay of the thermal stress tensor in \cref{eq:thermal-background-stress}, which is also proportional to $\Theta^{-2}$.

Thus, both the local energy density and the interval entropy of the thermal background approach their vacuum values with the same leading power of time.  For the late-time behavior of interval entropy after local operator quench, we again make use of the vacuum modular Hamiltonian. As discussed in the compact space case, the modular Hamiltonian provides a direct connection between the local energy density and the leading variation of entanglement entropy. On the infinite line, the vacuum modular Hamiltonian for an interval $A=[X-\ell/2,X+\ell/2]$ is
\begin{align}
 K_A^{(0)}
 &=2\pi\int_{-\ell/2}^{\ell/2}\dd x\,
 \frac{\ell^2/4-x^2}{\ell}
 T_{00}(X+x)+\text{constant}.
 \label{eq:app-line-modular-H}
\end{align}
Within the entanglement first-law approximation, the corresponding stress-sector contribution to the interval entropy is determined by the change in the expectation value of the vacuum modular Hamiltonian:
\begin{align}
    \Delta S_{A,\,T}^{\cO|\rm th}
    =\Delta\braket{K_A^{(0)}} 
    =2\pi
    \int_{-\ell/2}^{\ell/2}
    dx\,
    \frac{\ell^2/4-x^2}{\ell}
    \,
    \Delta\mathcal E(X+x,t),
\end{align}
where $\Delta\mathcal E=(\Delta T+\Delta\bar T)/(2\pi)$. For a sufficiently short interval, $\Delta\mathcal E(X+x,t) \simeq \Delta\mathcal E(X,t)$. The integral then simplifies to
\begin{align}
    \Delta S_{A,\,T}^{\cO|\rm th}
    &=2\pi \Delta\mathcal E(X,t)
    \int_{-\ell/2}^{\ell/2}
    dx\,
    \frac{\ell^2/4-x^2}{\ell}
    \nonumber\\
    &=\frac{\pi\ell^2}{3}\Delta\mathcal E(X,t)
    +\order(\ell^4).
    \label{eq:line-first-law}
\end{align}
We can now combine this relation with the late time energy density derived earlier. For a spinless primary operator, we have $h=\bar h=\Delta/2$. Substituting \cref{eq:late-line-stress} and its antiholomorphic counterpart into \cref{eq:line-first-law}, we obtain
\begin{align}
 \Delta S_{A,\,T}^{\cO|\rm th}
 &\simeq
 \frac{\pi^4\Delta B^2\ell^2}{96\delta^4t^4}
 \operatorname{sech}^4\!\left(\frac{\pi}{2\delta}\right).
 \label{eq:line-entropy-t4}
\end{align}
This $t^{-4}$ term is universal within the stress sector.  It is the leading operator-dependent entropy correction only when the $\cO\times\cO^\dagger$ OPE has a sufficient gap.  A scalar primary $\phi$ with $\Delta_\phi<1$ and nonzero $C_{\cO\cO^\dagger\phi}$ can produce a relative-entropy contribution of order $t^{-4\Delta_\phi}$, which decays more slowly than the stress contribution.

\section{Discussion}
\label{4:Discussion}
In this paper, we investigated the complex-time evolution following a local operator quench of a thermal Gibbs state in two-dimensional CFT. The interplay of initial thermal weights, operator-induced transitions, and Euclidean filtering controls the energy and entropy dynamics. While the Euclidean filter continuously suppresses higher-energy output states, leading to a monotonic decrease in the mean output energy, the global von Neumann entropy may not have the same behavior.

On a spatial circle, the discrete energy spectrum allows the Euclidean filter to select the lowest accessible energy eigenspace. For a full Gibbs ensemble with a unique and accessible vacuum, the state approaches the vacuum at late times, unlike the corresponding zero-temperature protocol, which selects the primary state. This difference arises from the additional transitions available in the thermal ensemble. At intermediate times, transitions compete according to their initial Boltzmann weights, operator matrix elements, and output energies. This competition is characterized by the lower convex hull of accessible transition, as illustrated by the two-transition model and the Ising CFT model. Thermofield purification further provides a complementary description of these transitions in terms of correlations between the two copies. For interval entropy, the vacuum modular Hamiltonian and relative entropy provide an exact relation that constrains the excess entropy, while the Holevo bounds control the entropy of mixtures of different primary states.

On an infinite line, the absence of an isolated lowest excited energy level prevents projection onto a discrete excited eigenstate. Instead, Euclidean filtering progressively concentrates the output-energy distribution near zero. Using thermal correlation functions and the conformal Ward identity, we obtained the evolution of the local energy density and its integrated contribution. At late times, the operator-induced excess stress tensor decays as $t^{-4}$, while the integrated excess energy decays as $t^{-3}$. By comparison, the stress tensor of the thermal background and its excess interval entropy relative to the vacuum exhibit a slower $t^{-2}$ decay. In the short-interval approximation, The stress-tensor contribution to the operator-dependent interval entropy also decays as $t^{-4}$, although lighter operators in the relevant OPE may produce more slowly decaying corrections.

The finite-volume selection mechanism is applicable to a broad class of CFTs, but its extension requires care when additional constraints or limiting procedures are introduced. In a semiclassical regime with a large density of states, competition between energy suppression, spectral degeneracy, and operator matrix elements may be more appropriately described by saddle-point analysis. Similarly, charge constraints can exclude the vacuum from the accessible output sector and modify the late-time state. A further limitation concerns the interval entropy, whose exact evaluation at finite temperature generally requires higher-point twist-operator correlation functions on replicated geometries. Future work could investigate these correlation functions to test the entropy estimates and relative-entropy corrections derived here, as well as extend the analysis to generalized thermal ensembles with conserved charges.

\section*{Acknowledgments}
We thank Dmitry S. Ageev for supervision and guidance throughout this project. This paper reports results that partially overlap with those in a related longer paper by Dmitry S. Ageev and Vladimir A. Bykov~\cite{Ageev2026dus}. The submission of this paper has been coordinated with that of~\cite{Ageev2026dus}.

\appendix
\section{Example 1: Two-transition Model}
\label{app:2channels}
To illustrate the transition-selection mechanism discussed in \cref{2.3:Finite-vol-selection}, we consider a two-transition model in which the allowable states are restricted to the vacuum and a primary state with energy $E_{\cO}>0$. The initial thermal state is described by the Gibbs ensemble as follows:
\begin{align}
    \rho = \frac{e^{-BH}}{Z} = p_{\cO,0}\ketbra{\cO}{\cO}
 +p_{0,0}\ketbra{0}{0},
\end{align}
where $p_{\cO,0}$ and $p_{0,0}$ indicate the probability of observing each state:
\begin{align}
    p_{\cO,0} &= \frac{e^{-BE_{\cO}}}{1+e^{-BE_{\cO}}},
    &
    p_{0,0} &= \frac{1}{1+e^{-BE_{\cO}}}.
\end{align}
When implementing local operator quenches, we further assume that the local operator is Hermitian and it connects these two states through the following transitions:
\begin{align}
    \ket0 \to \ket{\cO} \qquad
    \text{and} \qquad
    \ket{\cO} \to \ket{0}.
\end{align}
Other transitions are omitted in the analysis. The Hermitian property of the local operator ensures that the corresponding transition amplitudes are equal. Under this assumption, the local operator exchanges the probability of the vacuum and the primary state, which gives
\begin{align}
    \rho = p_{\cO,0}\ketbra{0}{0}
 +p_{0,0}\ketbra{\cO}{\cO}.
\end{align}
The subsequent complex-time evolution modifies the relative weights of these two output states through Euclidean filtering. The Lorentzian evolution, on the other hand, does not affect the probability because the density matrix is diagonal in the energy eigenbasis. The unnormalized density matrix is therefore given by
\begin{align}
    \tilde{\rho}(t) &= e^{-\frac{\alpha H}{2}}(\frac{e^{-BE_{\cO}}}{1+e^{-BE_{\cO}}}\ketbra{0}{0}
    +\frac{1}{1+e^{-BE_{\cO}}}\ketbra{\cO}{\cO})e^{-\frac{\alpha H}{2}}
    \nonumber\\
    &= \frac{e^{-BE_{\cO}}}{1+e^{-BE_{\cO}}}\ketbra{0}{0}
    +\frac{e^{-\alpha E_{\cO}}}{1+e^{-BE_{\cO}}}\ketbra{\cO}{\cO}.
\end{align}
After normalization, the density matrix becomes:
\begin{align}
 \rho(t)
 &=
 p_{\cO}\ketbra{\cO}{\cO}
 +p_0\ketbra{0}{0},
 \label{eq:binary-density}
 \\
 p_{\cO}
 &=\frac{1}{1+\ee^{\xi}},
 &
 p_0&=\frac{1}{1+\ee^{-\xi}},
 \label{eq:binary-probabilities}
\end{align}
where $\xi = E_{\cO}(\alpha - B)$. The resulting logistic distribution describes a continuous transfer from the primary state to the vacuum as the Euclidean filtering parameter $\alpha$ increases. In particular, the two states have the same probabilities at $\alpha=B$. 

The global von Neumann entropy can be evaluated directly from these probabilities:
\begin{align}
    S_{global} &= -\Tr(\rho(t)\log(\rho(t)))
    \nonumber\\
    &=-p_{\cO}\log(p_{\cO}) - p_0\log(p_0)
    \nonumber\\
    &=\log\!\left(2\cosh\frac{\xi}{2}\right)
 -\frac{\xi}{2}\tanh\frac{\xi}{2}.
 \label{eq:EE-2channel}
\end{align}
The differentiation of $S_{global}$ with respect to $\xi$ implies that the global entropy reaches its maximum value $\log2$ when $\alpha=B$. 

This crossover behavior also admits a geometric interpretation in terms of the supporting line diagram introduced in \cref{2.3:Finite-vol-selection}. The two allowed transitions correspond to the points shown in Figure~\ref{fig:3}, and their relative dominance is determined by the slope $-\alpha/B$ of the supporting line. As the Euclidean filtering parameter increases, the dominant transition changes from the $\ket0 \to \ket{\cO}$ transition to the $\ket{\cO} \to \ket{0}$ transition. By the Hermitian property of $\cO$, we have
\begin{align}
    g_{\cO0}
 &=\absq{\bra{\cO}\cO\ket{0}} = g_{0\cO}.
\end{align}
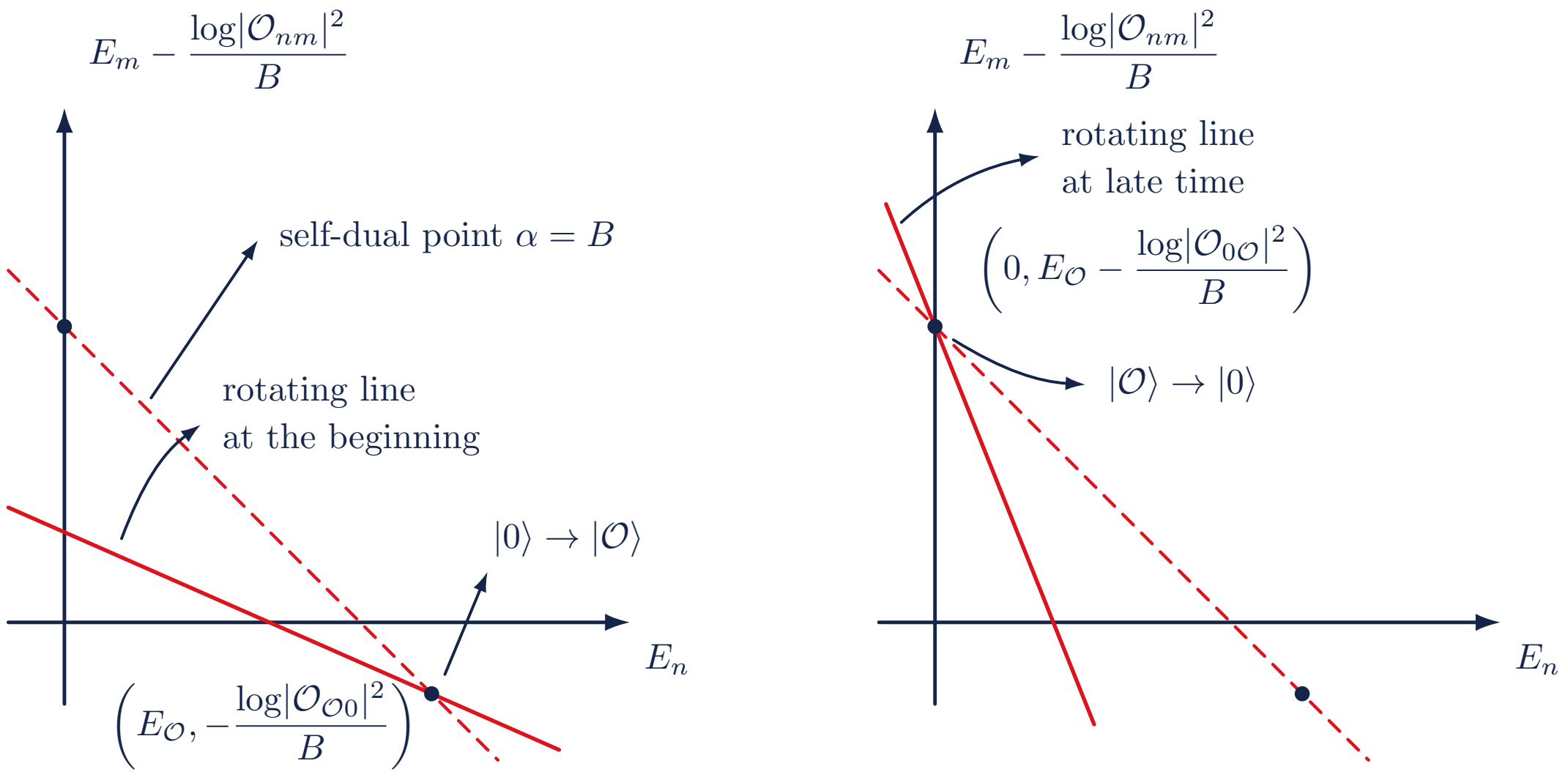
\begin{figure}[htbp]
\centering
\resizebox{0.48\linewidth}{!}
{%
\begin{tikzpicture}
  \PlotBox
  \Axes
  \coordinate (selfdual) at (0,2.90);
  \coordinate (ground) at (3.60,-.70);
  \draw[family] (-.55,3.45)--(4.25,-1.35);
  \draw[support] (-.55,1.126)--(4.85,-1.250);
  \MarkPoint{selfdual}
  \MarkPoint{ground}
  \draw[callout] (0.85,2.20)--(1.90,3.75);
  \node[annotation,anchor=west] at (2.05,3.78)
    {self-dual point $\alpha=B$};
  \draw[callout] (.56,.82)
    .. controls (.76,1.35) and (.96,1.66) .. (1.34,1.94);
  \node[annotation,anchor=west] at (1.49,2.03)
    {rotating line\\at the beginning};
  \draw[callout] (3.73,-.51)--(4.15,.50);
  \node[annotation,anchor=south west] at (4.14,.58)
    {$\ket{0}\to\ket{\mathcal{O}}$};
  \node[annotation,anchor=north] at (1.95,-0.52)
    {$\left(E_{\mathcal{O}},-\dfrac{\log\lvert \mathcal{O}_{\mathcal{O}0}\rvert^2}{\Denom}\right)$};
\end{tikzpicture}
}%
\hfill%
\resizebox{0.48\linewidth}{!}
{%
\begin{tikzpicture}
  \PlotBox
  \Axes
  \coordinate (selfdual) at (0,2.90);
  \coordinate (ground) at (3.60,-.70);
  \draw[family] (-.55,3.45)--(4.25,-1.35);
  \draw[support] (-.48,4.10)--(1.56,-1.00);
  \MarkPoint{selfdual}
  \MarkPoint{ground}
  \draw[callout] (-.33,3.92)
    .. controls (.10,4.32) and (.55,4.48) .. (1.03,4.57);
  \node[annotation,anchor=west] at (1.18,4.57)
    {rotating line\\at late time};
  \node[annotation,anchor=south west] at (.35,2.97)
    {$\left(0,E_{\mathcal{O}} -\dfrac{\log\lvert \mathcal{O}_{0\mathcal{O}}\rvert^2}{\Denom}\right)$};
  \draw[callout] (.18,2.77)
    .. controls (.68,2.46) and (1.02,2.36) .. (1.48,2.33);
  \node[annotation,anchor=west] at (1.63,2.33)
    {$\ket{\mathcal{O}}\to\ket{0}$};
\end{tikzpicture}
}
\caption{Supporting line diagram for the two-transition model: For large $B$ and small $\alpha$, the dominant transition is $\ket0 \to \ket{\cO}$. At the critical time, the two transitions have the same weight. After the crossover $\ket{\cO} \to \ket{0}$ becomes dominant. \label{fig:3}}
\end{figure}
At the self-dual point $\alpha=B$, the weight of the two transitions coincides, giving
\begin{align}
    \cP_{0\leftarrow \cO} &= \cP_{\cO \leftarrow 0},
    \nonumber\\
    e^{-\alpha E_{\cO}}g_{\cO0} &= e^{-BE_{\cO}}g_{0\cO}.
    \label{eq:crossover-equation-2channel}
\end{align}
Applying \cref{eq:alpha-def}, the critical time for the crossover condition is:
\begin{align}
    t = \frac{B - 2\epsilon}{2\delta}.
\end{align}
Note that this crossover is reached at a positive time only when $B>2\epsilon$. If $B\leq2\epsilon$, the system begins on the vacuum-dominated side of the crossover, and its global von Neumann entropy continuously decreases throughout the subsequent complex-time evolution.

The global entropy can also be interpreted as the entanglement entropy of a thermofield double state after purification. We start from the TFD state
\begin{align}
    \ket{\phi(0)} = \frac{1}{\sqrt{1+e^{-BE_{\cO}}}}
 \ket{0}_L\ket{0^*}_R
 +\frac{e^{-\frac{B}{2}E_{\cO}}}{\sqrt{1+e^{-BE_{\cO}}}}
 \ket{\cO}_L\ket{\cO^*}_R.
\end{align}
Then, we apply the local operator and the complex-time evolution only to the left subsystem. The resulting normalized pure state is given by
\begin{align}
    \ket{\phi(t)} = \sqrt{p_{\cO}}\,
 \ee^{-\ii tE_{\cO}}
 \ket{\cO}_L\ket{0}_R
 +\ee^{\ii\varphi}\sqrt{p_0}\,
 \ket{0}_L\ket{\cO^*}_R.
 \label{eq:normalised-TFD}
\end{align}
Taking the partial trace of the right subsystem, \cref{eq:normalised-TFD} reproduces the density matrix described in \cref{eq:binary-density}. Therefore, the entanglement entropy between the two copies equals the global von Neumann entropy of the mixed output state.

\section{Example 2: Ising CFT}
\label{app:ising}
We now extend the analysis of the two-transition model to a model with three competing transitions. The critical Ising CFT provides a setup in which the spin primary introduces an additional channel that can modify the sequence of dominant transitions. To show this effect, we restrict the initial thermal ensemble to the three primary states associated with the identity, spin, and energy operators, whose scaling dimensions are given by:
\begin{align}
 \Delta_{\one}&=0,
 &
 \Delta_\sigma&=\frac18,
 &
 \Delta_\epsilon&=1.
 \label{eq:app-Ising-dimensions}
\end{align}
Using the equation for the shifted Hamiltonian \cref{eq:shifted-CFT-H}, the energies of the three primary states are as follows:
\begin{align}
 E_{\one}&=0,
 &
 E_\sigma&=\frac18\omega,
 &
 E_\epsilon&=\omega.
 \label{eq:app-Ising-dimensions}
\end{align}
The initial Gibbs ensemble is defined as the mixture of three components:
\begin{align}
    \rho(0) = \frac{1}{Z_0}(1 \cdot \ketbra{0}{0} + 
    e^{-\frac18\omega B}\ketbra{\sigma}{\sigma} + e^{-\omega B} \ketbra{\epsilon}{\epsilon}),
\end{align}
where the normalization factor is described as
\begin{align}
    Z_0 = 1 + e^{-\frac18\omega B} + e^{-\omega B}.
\end{align}
Contributions from other descendant states are omitted based on the assumption. We choose the energy primary $\epsilon$ as the local operator. When applying this local operator, the Ising fusion rules select the three transitions:
\begin{align}
    &\ket{0} \to \ket{\epsilon},
    &
    &\ket{\sigma} \to \ket{\sigma},
    &
    &\ket{\epsilon} \to \ket{0}.
\end{align}
In contrast to the previous two-transition model, these transitions do not have the same transition amplitudes. Their competition is therefore determined jointly by the input Boltzmann weights, the output Euclidean filtering factor, and the corresponding operator matrix elements. 

The three unnormalized transition weights follow directly from the general expression in \cref{eq:channel-weight}. To express the operator matrix element clearly, denote
\begin{align}
 g_{\epsilon0}
 &=\absq{\bra{\epsilon}\epsilon\ket{0}}=g_{0\epsilon},
 &
 g_{\sigma\sigma}
 &=\absq{\bra{\sigma}\epsilon\ket{\sigma}}, 
 &
 r=g_{\sigma\sigma}/g_{\epsilon0}.
 \label{eq:app-Ising-g}
\end{align}
After normalization, the density matrix at time $t$ is expressed as

\begin{align}
    \rho(t) = \frac{1}{Z}(1 \cdot \ketbra{\epsilon}{\epsilon} + r
    e^{\zeta}\ketbra{\sigma}{\sigma} + e^{\xi} \ketbra{0}{0}),
    \label{eq:ising-density}
\end{align}
\begin{align}
    Z &= 1 + re^{\zeta} + e^{\xi},
    &
    \zeta &= \frac78\omega\alpha - \frac18\omega B,
    &
    \xi = \omega(\alpha - B).
\end{align}
The resulting global von Neumann entropy is given by:
\begin{align}
    S_{global} &= -\Tr(\rho(t)\log(\rho(t)))
    \nonumber\\
    &=-p_{\epsilon}\log(p_{\epsilon}) - p_0\log(p_0) - p_{\sigma}\log(p_{\sigma})
    \nonumber\\
    &=\log(1 + re^{\zeta} + e^{\xi}) - \frac{re^{\zeta}(\zeta+\log r)+\xi e^{\xi}}{1 + re^{\zeta} + e^{\xi}}.
 \label{eq:EE-ising}
\end{align}
Unlike the two-transition model, the presence of a third transition allows a more complicated entropy profile, potentially involving distinct enhancements near crossovers. 

\begin{figure}[htbp]
\centering
\resizebox{0.48\linewidth}{!}
{%
\begin{tikzpicture}
  \PlotBox
  \Axes
  \coordinate (upper) at (0,4.20);
  \coordinate (middle) at (.65,.35);
  \coordinate (lower) at (4.90,-.45);
  \draw[family] (-.08,4.67385)--(.845,-.805);
  \draw[family] (-.65,.594706)--(5.55,-.572353);
  \draw[support] (-.65,.2715)--(5.55,-.5345);
  \MarkPoint{upper}
  \MarkPoint{middle}
  \MarkPoint{lower}
  \draw[callout] (2.45,0.11)
    .. controls (2.45,.56) and (2.62,1.23) .. (3.33,1.68);
  \node[annotation,anchor=south west] at (3.43,1.68)
    {Boundary 1};
    \draw[callout] (0.30,3.11)
    .. controls (0.45,3.36) and (0.62,3.53) .. (1.33,3.98);
  \node[annotation,anchor=south west] at (1.43,3.98)
    {Boundary 2};
  \draw[callout] (1.15,.11)
    .. controls (1.25,.56) and (1.42,1.23) .. (2.38,2.49);
  \node[annotation,anchor=south west] at (2.43,2.68)
    {rotating\\support line};
  \draw[callout] (4.80,-.26)
    .. controls (4.67,.16) and (4.60,.46) .. (4.64,.72);
  \node[annotation,anchor=south] at (4.62,.85)
    {$\ket{0}\to\ket{\epsilon}$};
  \node[annotation,anchor=north] at (3.35,-0.42)
    {$\left(\omega,-\dfrac{\log\lvert O_{\epsilon 0}\rvert^2}{\Denom}\right)$};
\end{tikzpicture}
}%
\hfill%
\resizebox{0.48\linewidth}{!}
{%
\begin{tikzpicture}
  \PlotBox
  \Axes
  \coordinate (upper) at (0,4.20);
  \coordinate (middle) at (.65,.35);
  \coordinate (lower) at (4.90,-.45);
  \draw[family] (-.08,4.67385)--(.845,-.805);
  \draw[family] (-.65,.594706)--(5.55,-.572353);
  \draw[support] (-.60,1.60)--(2.00,-1.00);
  \MarkPoint{upper}
  \MarkPoint{middle}
  \MarkPoint{lower}
  \draw[callout] (4.00,-0.24)
    .. controls (4.45,.56) and (4.62,1.23) .. (4.73,1.58);
  \node[annotation,anchor=south west] at (4.43,1.68)
    {Boundary 1};
    \draw[callout] (0.30,3.11)
    .. controls (0.45,3.36) and (0.62,3.53) .. (1.33,3.98);
  \node[annotation,anchor=south west] at (1.43,3.98)
    {Boundary 2};
  \draw[callout] (-.35,1.60)
    .. controls (.15,2.27) and (.66,2.68) .. (1.25,2.96);
  \node[annotation,anchor=west] at (1.42,3.06)
    {rotating line\\at intermediate time};
  \draw[callout] (.69,.57)
    .. controls (.72,1.10) and (.78,1.46) .. (1.08,1.67);
  \node[annotation,anchor=west] at (1.25,1.83)
    {$\ket{\sigma}\to\ket{\sigma}$};
  \node[annotation,anchor=south west] at (1.02,.61)
    {$\left(\dfrac{\omega}{8},
      \dfrac{\omega}{8}-\dfrac{\log\lvert O_{\sigma\sigma}\rvert^2}{\Denom}
      \right)$};
\end{tikzpicture}
}%
\hfill%
\resizebox{0.48\linewidth}{!}
{%
\begin{tikzpicture}
  \PlotBox
  \Axes
  \coordinate (upper) at (0,4.20);
  \coordinate (middle) at (.65,.35);
  \coordinate (lower) at (4.90,-.45);
  \draw[family] (-.08,4.67385)--(.845,-.805);
  \draw[family] (-.65,.594706)--(5.55,-.572353);
  \draw[support] (-.055,4.75)--(.515,-.95);
  \MarkPoint{upper}
  \MarkPoint{middle}
  \MarkPoint{lower}
  \draw[callout] (4.00,-0.24)
    .. controls (4.45,.56) and (4.62,1.23) .. (4.73,1.58);
  \node[annotation,anchor=south west] at (4.43,1.68)
    {Boundary 1};
    \draw[callout] (0.60,1.11)
    .. controls (0.75,1.21) and (1.00,1.31) .. (1.33,1.38);
  \node[annotation,anchor=south west] at (1.43,1.28)
    {Boundary 2};
  \node[annotation,anchor=south west] at (.40,4.25)
    {$\left(0,\omega-\dfrac{\log\lvert O_{0\epsilon}\rvert^2}{\Denom}\right)$};
  \draw[callout] (.15,4.05)--(.69,3.65);
  \node[annotation,anchor=west] at (.84,3.58)
    {$\ket{\epsilon}\to\ket{0}$};
  \draw[callout] (.26,2.27)--(1.24,2.65);
  \node[annotation,anchor=west] at (1.40,2.69)
    {rotating support\\line at late time};
\end{tikzpicture}
}
\caption{Supporting line diagram for the Ising CFT example: The first panel shows the dominant transition $\ket0 \to \ket{\epsilon}$. After the first boundary, the spin-preserving transition $\ket{\sigma} \to \ket{\sigma}$ becomes dominant. Finally, transition $\ket{\epsilon} \to \ket{0}$ dominates at late times. \label{fig:4}}
\end{figure}
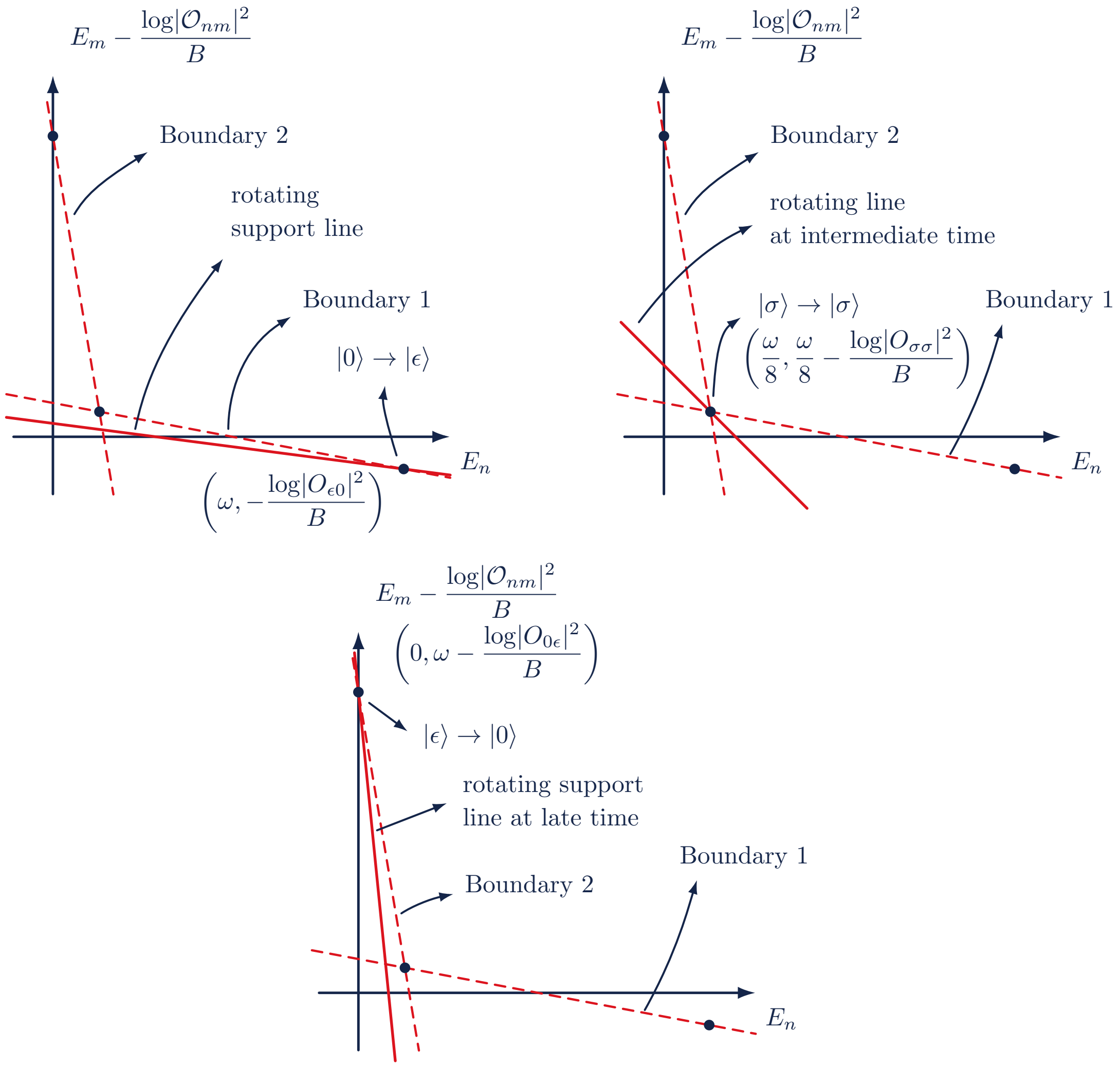

To identify the dominant transitions, we apply the supporting line construction introduced in \cref{2.3:Finite-vol-selection}. The three accessible channels correspond to three points in the plane of output energy and shifted input energy, as illustrated in Figure~\ref{fig:4}. As the Euclidean filtering parameter increases, the supporting line rotates and selects the transition with the largest weight. 

The first equal-weight boundary is determined by the competition between the $\ket{0} \to \ket{\epsilon}$ transition and the $\ket{\sigma} \to \ket{\sigma}$ transition. Equating their unnormalized weights gives
\begin{align}
 g_{\epsilon0}\ee^{-\alpha\omega}
 &=g_{\sigma\sigma}
 \ee^{-\frac{\alpha+B}{8}\omega}.
 \label{eq:app-Ising-boundary1-eq}
\end{align}
This gives the corresponding crossover time
\begin{align}
 \alpha_1
 &=\frac{B}{7}
 +\frac{8}{7\omega}
 \log\frac{g_{\epsilon0}}{g_{\sigma\sigma}},
 &
 t_1 = -\frac{\epsilon}{\delta} + \frac{B}{14\delta} + \frac{4}{7\delta\omega}\log\frac{g_{\epsilon0}}{g_{\sigma\sigma}}.
 \label{eq:app-Ising-boundary1}
\end{align}
The second boundary is obtained by comparing the spin-preserving transition $\ket{\sigma} \to \ket{\sigma}$ and energy-to-vacuum transition $\ket{\epsilon} \to \ket{0}$. This will give the equality condition
\begin{align}
 g_{\sigma\sigma}
 \ee^{-\frac{\alpha+B}{8}\omega}
 &=g_{\epsilon0}\ee^{-B\omega},
 \label{eq:app-Ising-boundary2-eq}
\end{align}
and the corresponding crossover time
\begin{align}
 \alpha_2
 &=7B+\frac{8}{\omega}
 \log\frac{g_{\sigma\sigma}}{g_{\epsilon0}},
 \label{eq:app-Ising-boundary2}
 &
 t_2 = -\frac{\epsilon}{\delta} + \frac{7B}{2\delta} + \frac{4}{\delta\omega}\log\frac{g_{\sigma\sigma}}{g_{\epsilon0}}.
\end{align}
These two boundaries describe successive changes in the dominant output state only when their ordering satisfies $\alpha_1<\alpha_2$. Under this condition, and provided that $\alpha \ll B$ such that the first boundary is met at some intermediate time $t$, the system passes from the energy-dominated state through an intermediate spin-dominated state before approaching the vacuum.

Finally, we examine the purification of the initial thermal state. The initial thermofield-double state is given by
\begin{align}
    \ket{\phi(0)} = \frac{1}{\sqrt{Z_0}}(
 1 \cdot \ket{0}_L\ket{0^*}_R
 +e^{-\frac{\omega B}{16}}
 \ket{\sigma}_L\ket{\sigma^*}_R
 +e^{-\frac{\omega B}{2}}
 \ket{\epsilon}_L\ket{\epsilon^*}_R).
\end{align}
After inserting the primary operator $\epsilon$ and the complex evolution operator only on the left subsystem, the normalized TFD state at time $t$ can be written as:
\begin{align}
    \ket{\phi(t)} = 
 e^{-it\omega}\sqrt{p_{\epsilon}} \ket{\epsilon}_L\ket{0^*}_R + 
 e^{-it\omega/8}\sqrt{p_{\sigma}}
 \ket{\sigma}_L\ket{\sigma^*}_R + 
 e^{i\varphi}\sqrt{p_{0}}
 \ket{0}_L\ket{\epsilon^*}_R.
 \label{eq:normalised-TFD-ising}
\end{align}
By tracing out the right subsystem, \cref{eq:normalised-TFD-ising} reproduces the density matrix described in \cref{eq:ising-density}. The entanglement entropy of this TFD state is also the same as the global von Neumann entropy calculated in \cref{eq:EE-ising}.

\section{Semiclassical scaling and ensemble constraints}
\label{app:largec}

This section extends the exact discrete-spectrum results of \cref{2:Compact-evolution} to two setups in which the conclusions of the finite-volume analysis require modification. We begin by considering the previous two transition model, but with $E_{\cO}\sim c$. In this case, the logistic crossover sharpens into a semiclassical transition. Applying \cref{eq:Q-spectral} to this two-transition model, we can write the normalization factor as

\begin{align}
 \cQ
 &=2g\,
 \ee^{-\frac12(B+\alpha)E_{\cO}}
 \cosh\!\left[
 \frac12(\alpha-B)E_{\cO}
 \right],
 \label{eq:binary-Q-largec}
\end{align}
where $g=\absq{\bra{\cO}\cO\ket{0}}$.  At fixed $\alpha-B\neq0$, by the identity $\log(2\cosh x)=|x|+\log(1+\ee^{-2|x|})$, we have
\begin{align}
    -\log\frac{\cQ}{g} &= \frac12(\alpha+B)E_{\cO}-|\frac12(\alpha-B)E_{\cO}|-\log(1+\ee^{-2|\frac12(\alpha-B)E_{\cO}|}).
    \label{eq:-logQ/g}
\end{align}
At large $c$, the last term vanishes. If $\alpha<B$, then the right-hand side of \cref{eq:-logQ/g} equals to $\alpha E_{\cO}$. On the other hand, for $\alpha>B$, the right-hand side approaches $BE_{\cO}$ in the large $c$ limit. Thus, at large $c$ we have
\begin{align}
 -\log\frac{\cQ}{g}
 &\longrightarrow
 E_{\cO}\min(B,\alpha).
 \label{eq:binary-cusp}
\end{align}
Therefore, a cusp develops at the self-dual point $\alpha=B$ in the $c\rightarrow\infty$ limit. The smoothing region has width $|\alpha-B|\sim c^{-1}$, while the universal double-scaling coordinate is $\xi=E_{\cO}(\alpha-B)$.

The same conclusion cannot be promoted to a generic large-$c$ CFT without including spectral entropy and OPE statistics. In this case, as the number of state grows and the energy increases, it is necessary to group states into energy shells. The normalization factor is therefore written as
\begin{align}
 \cQ
 &\simeq
 \int\dd E_n\dd E_m\,
 \exp\!\left[
 S(E_n)+S(E_m)
 -\alpha E_n-BE_m
 \right]
 \overline{\absq{\cO_{nm}}},
 \label{eq:largec-shell-integral}
\end{align}
where $S(E_n)$ denotes the microcanonical entropy at energy $E_n$. This integral is dominated by its saddle, which minimizes
\begin{align}
 I(E_n,E_m)
 &=\alpha E_n+BE_m
 -S(E_n)-S(E_m)
 -\log\overline{\absq{\cO_{nm}}}.
 \label{eq:largec-effective-action}
\end{align}
Comparing with the unnormalized weight defined in \cref{eq:channel-weight}, the above definition has two additional terms related to the microcanonical entropy of $E_n$ and $E_m$. Since $S(E_n)$ grows as the energy increases, higher energy tends to decrease $I(E_n, E_m)$ and therefore increases the chance of becoming dominant. By contrast, higher energy will increase the term $\alpha E_n+BE_m$, which tends to increase $I(E_n, E_m)$ and decrease the chance of becoming dominant. Thus, at intermediate time, the dominant transition varies in a more complex way. 

If the minimum of $I(E_n, E_m)$ is mainly determined by the energy term $\alpha E_n+BE_m$, a heavy vacuum--primary saddle is possible and the cusp still remains. However, if the cause is mainly due to the microcanonical entropy term $-S(E_n)-S(E_m)$, such as a dense family of heavy states or mainly due to exponentially small matrix elements, the cusp may move or be removed.  The finite-dimensional transition hull is therefore replaced at large $c$ by an entropy-dressed hull.

When a finite number of semiclassical branches dominates and the global state is an incoherent mixture, the interval entropy obeys the Holevo bounds \cref{eq:Holevo-bounds}.  The branch entropies are of order $c$, whereas the mixing entropy is at most $O(1)$, and therefore
\begin{align}
 S_A
 &=\sum_a p_aS_A^{(a)}+O(1).
 \label{eq:largec-weighted-entropy}
\end{align}
For the vacuum and a spinless heavy primary, the two relevant branch entropies are
\begin{align}
 S_A^{(0)}
 &=\frac{c}{3}
 \log\!\left[
 \frac{L}{\pi\epsilon_{\rm UV}}
 \sin\!\left(\frac{\pi\ell}{L}\right)
 \right],
 \nonumber\\
 S_A^{(\cO)}
 &=\frac{c}{3}
 \log\!\left[
 \frac{L}{\pi\epsilon_{\rm UV}\gamma}
 \sinh\!\left(\frac{\pi\gamma\ell}{L}\right)
 \right],
 \label{eq:largec-branch-entropies}
\end{align}
with $\gamma^2=24h_{\cO}/c-1$, subject to the usual choice of geodesic or conformal-block branch~\cite{Asplund2015,Bai2026}. In a multi-phase hull, the leading entropy becomes a piecewise weighted collection of the corresponding primary or descendant branch entropies rather than a single vacuum--BTZ interpolation.

Another setup is related to superselection constraints, which means a conserved charge removes the vacuum from the accessible output. Assume that charge $Q$ is conserved and has the following commutation relationship with the local operator
\begin{align}
 [Q,\cO_q]&=q\cO_q,
 \label{eq:charged-operator}
\end{align}
then an initial state restricted to charge $Q_0$ has output support only in charge $Q_0+q$.  Unless $Q_0+q=0$, the vacuum is inaccessible and at late time, the Euclidean filter only selects the lowest state in the output charge sector which does not include the vacuum. 

We can illustrate this point by appropriately generalizing the previous two transition model. Let the initial density matrix be a grand-canonical ensemble
\begin{align}
 \rho_{B,\mu}
 &\propto\ee^{-B(H-\mu Q)},
 \label{eq:grand-canonical}
\end{align}
while making other conditions unchanged. Recall that the previous crossover point between two transitions occurs at the self dual point $\alpha=B$, and the corresponding equation is \cref{eq:crossover-equation-2channel}. However, in the grand-canonical ensemble case, this equation should be modified as
\begin{align}
    g_+ \ee^{-\alpha E_q} = g_- \ee^{-B(E_{-q}+\mu q)},
\end{align}
where $E_q$ indicates output energy with charge $q$, which is the effect of local operator quenches after the vacuum. The transition amplitude from the vacuum to output state is represented by $g_+$. On the other hand, $E_{-q}$ denotes the input energy with charge $-q$, which turns to the vacuum output after the insertion of local operator represented by $g_-$. Simplifying the equation gives
\begin{align}
 \alpha E_q
 &=B(E_{-q}+\mu q)
 +\log\frac{g_+}{g_-},
 \label{eq:chemical-crossover}
\end{align}
provided that the grand-canonical trace is stable and these channels dominate.  Since the transition amplitude $g_+$ and $g_-$ are in general different, the exact $B\leftrightarrow\alpha$ duality is generally lost.




\end{document}